\documentclass[reprint,
 amsmath,amssymb,
 aps,prb,
 nobalancelastpage
]{revtex4-2}

\usepackage{graphicx}
\usepackage{dcolumn}
\usepackage{bm}
\usepackage{makecell}
\usepackage[percent]{overpic}
\usepackage{placeins}

\usepackage{amsbsy}
\usepackage{wasysym}
\usepackage{bm}
\usepackage{color}
\usepackage{textcomp}
\usepackage{gensymb}
\usepackage[breaklinks,colorlinks = true,linkcolor = red,urlcolor=cyan,citecolor=red]{hyperref}
\usepackage{array}
\usepackage{float}
\usepackage{float}
\usepackage{soul}

\usepackage{comment}
\usepackage{dcolumn,multirow}

\begin{document}

\title{
Quantum geometry pinch points from electronic chirality reconstruction of quadratic band touchings and application to Mn$_3$Si$_2$Te$_6$
}

\author{Miao Li}
\email{miaoli@gatech.edu}
\affiliation{
School of Physics,
Georgia Institute of Technology,
Atlanta, Georgia 30332, USA
}
\author{Arnab Seth}
\altaffiliation[Current affiliation: ]{Korea Advanced Institute of Science and Technology (KAIST)}
\affiliation{
School of Physics,
Georgia Institute of Technology,
Atlanta, Georgia 30332, USA
}

\author{Itamar Kimchi}
\email{ikimchi3@gatech.edu}
\affiliation{
School of Physics,
Georgia Institute of Technology,
Atlanta, Georgia 30332, USA
}
\date{December 1, 2026}

\begin{abstract}

We study the reconstruction of a quadratic band touching (QBT)
on a $p$-orbital triangular lattice model with imaginary chiral hopping $h_0$.
The chirality pattern has a three-site unit cell
which breaks $C_6$ rotational symmetry to $C_3$
and is motivated by spin-orbit coupling to the ordered moments in the magnetic chalcogenide Mn$_3$Si$_2$Te$_6$.
As expected, the trigonal symmetry reconstructs the QBT into 3+1 Dirac cones
with gaps opened by the time-reversal breaking.
However, here we find that while the QBT reconstruction
occurs at order $h_0$,
the Dirac gap is suppressed to cubic order $h_0^3$.
Such a hierarchy of scales, which can also arise in other settings, produces sharply peaked features which we refer to as ``pinch points'' in the quantum geometric tensor.
We compute the anomalous Hall conductivity, orbital magnetization, magnetic circular dichroism, and longitudinal optical conductivity, finding unusual nonmonotonic behavior produced by the quantum geometry pinch points.
We comment on applications including to the unusual colossal magnetoresistance of Mn$_3$Si$_2$Te$_6$ and to bilayer and $n$-layer rhombohedral graphene.

\end{abstract}

\maketitle

\tableofcontents

\section{Introduction}

Quadratic band touching points (QBTs)
provide a canonical example of higher-order band degeneracies in two-dimensional
fermionic systems~\cite{sun_topological_2009}. QBTs can
carry a Berry phase of \(\pm 2\pi\),
and when allowed by symmetry may reconstruct
into multiple Dirac cones while
preserving the total winding \cite{mikitik_electron_2008,mccann_landaulevel_2006}.
As evident from the Berry phase, the QBT reconstruction involves more than just the energy spectrum:
a QBT carries
a nontrivial momentum-space geometry encoded in its Bloch wave functions~\cite{hwang_wavefunction_2021,jung_quantum_2024,oh_magnetic_2026,ezawa_analytic_2024,oh_massinvariant_2026}.
This geometry is characterized by the quantum geometric tensor (QGT),
whose real part defines the quantum metric, measuring the distance
between neighboring Bloch states in momentum space, while its imaginary
part determines the Berry curvature, which captures the geometric
phase accumulated as the crystal momentum evolves
~\cite{anandan_geometry_1990,berry_quantal_1984,provost_riemannian_1980,kolodrubetz_geometry_2017,verma_instantaneous_2025,verma_quantum_2025,yu_quantum_2025}.
The quantum geometry similarly constrains how higher-order band touchings can
reconstruct into collections of lower-winding nodes whose total topological
charge matches that of the parent touching.

The fate of  QBTs is strongly constrained by crystalline symmetry. For winding-two QBTs, sufficiently high rotational symmetry, such as \(C_4\) or \(C_6\), can forbid the lower-order momentum terms that would otherwise split the touching. Lowering the rotational symmetry can allow these terms and reconstruct the QBT into symmetry-related Dirac cones without changing the total winding. The \(C_6\rightarrow C_3\) case is particularly relevant:
trigonal symmetry permits a central Dirac cone together with a symmetry-related
multiplet of off-center cones. This type of reconstruction arises naturally in
systems with honeycomb, kagome, or triangular lattice structure, where
threefold rotational symmetry is common.

Our work investigates a possible reconstruction of 2D QBTs by  a spatially-nonuniform pattern of time-reversal breaking, which is associated with electronic chirality. This analysis is motivated by the ferrimagnetic nodal-line semiconductor Mn$_3$Si$_2$Te$_6$.
We focus on a $p$-orbital realization of a QBT: a two-orbital $p_x,p_y$ model on a triangular lattice, whose orbital symmetry naturally produces a quadratic band touching
at the Brillouin-zone center
~\cite{liang_topological_2016,zhang_coupling_2018,hua_topological_2022}.
We examine how the quantum geometry of a QBT changes
when it reconstructs into multiple Dirac cones, and
whether the geometric weight becomes localized near
the reconstructed nodes.

Mn$_3$Si$_2$Te$_6$ has recently elicited increasing interest since it exhibits an unusual and strongly anisotropic
magnetotransport response: for a magnetic field along the magnetically hard
$c$ axis, the $ab$-plane longitudinal resistivity is suppressed by about
seven orders of magnitude, whereas the response is much weaker for fields in
the easy $ab$ plane, where the ferrimagnetic moments rapidly saturate
~\cite{ni_colossal_2021,seo_colossal_2021,zhang_control_2022,
cao_emergent_2025,gu_unconventional_2024,liu_colossal_2026,may_magnetic_2017}.
The same $c$-axis field produces an $ab$-plane magnetostriction of order
$10^{-4}$, indicating coupling among magnetic, orbital, and lattice degrees
of freedom. This behavior differs qualitatively from conventional
double-exchange CMR, where field-induced spin polarization suppresses
spin-disorder scattering and enhances the bandwidth
~\cite{schiffer_low_1995,anderson_considerations_1955,degennes_effects_1960}.
Experiments have therefore motivated a description involving both
ferrimagnetic Mn spin moments and orbital moments associated with extended
chiral orbital currents
~\cite{zhang_control_2022,zhang_currentsensitive_2024,cao_emergent_2025,
fang_electrothermal_2025}, although their microscopic origin remains under
investigation.

If these orbital moments arise from extended current circulation, their
predominantly $ab$-plane character motivates a minimal two-dimensional
description within a representative Te layer. The Te sites form a triangular
lattice, while the crystal-field and magnetic environments generated by the
Mn ions above and below the plane distinguish different Te triangles and
enlarge the effective unit cell to three sites. This motivates a minimal
three-site triangular-lattice model of Te $p_x,p_y$ orbitals with
bond-dependent time-reversal-breaking hopping. Our aim is not to reproduce
the full electronic structure or provide a microscopic theory of the CMR,
but to isolate the low-energy consequences of triangular-lattice orbital
physics in a spatially nonuniform time-reversal-breaking environment.

We begin by constructing a minimal three-site triangular-lattice tight-binding model  that captures the relevant symmetry and orbital structure associated with the Mn--chalcogen triangular units in \(\mathrm{Mn}_3\mathrm{Si}_2\mathrm{Te}_6\). The model retains a spin-polarized Te $p$-orbital doublet and hosts a symmetry-protected QBT at $\Gamma$ in the time-reversal-symmetric limit. A nonuniform imaginary hopping on the inner-triangle bonds \(h_0\) is introduced as an effective TR-breaking term motivated by the local Mn magnetic environment. The parameter \(h_0\), which encodes the orbital coupling to magnetic order, can thus be experimentally controlled by all tuning knobs that modify magnetic order, including temperature and external magnetic field.

We find that the single TR-breaking perturbation controls the momentum-space reconstruction and the mass scale, at different orders in \(h_0\). The leading momentum-dependent term is linear in both \(h_0\) and momentum, reconstructing the QBT into one central and three symmetry-related displaced Dirac features with \(q^\ast\propto h_0\). By contrast, a selection rule and a wavefunction-induced linear cancellation suppress the leading mass term to \(m\propto h_0^3\). The corresponding Dirac velocity scales as \(v_D\sim h_0\), so the characteristic momentum widths of both the Berry-curvature and quantum-metric structures are set by \(|m|/v_D\sim h_0^2\), parametrically smaller than their separation \(q^\ast\sim h_0\) in the weak-\(h_0\) limit. The reconstruction therefore produces parametrically concentrated quantum geometry near the central and satellite massive-Dirac regions, which we denote as quantum geometry pinch points.
Similar quantum geometry pinch points have previously been identified and discussed in terms of their contribution to nonlinear responses \cite{mercaldo_orbital_2023}, which are known to arise from features in quantum geometry \cite{das_intrinsic_2023,ahn_lowfrequency_2020,jiang_revealing_2025,ahn_riemannian_2022,ghosh_probing_2024,sodemann_quantum_2015,ma_observation_2019,das_intrinsic_2023}; here we show how the pinch points can arise and produce significant contributions already at the level of linear responses.

In particular, we find that the quantum geometry pinch points produce unusual nonmonotonic response curves as a function of $h_0$ and thus of the external magnetic field, temperature, or other control parameters. The anomalous Hall conductivity, orbital magnetization, and magnetic circular dichroism probe the Berry-curvature sector (with differing energy weightings of Berry curvature), while the regular longitudinal optical conductivity probes the quantum-metric sector. As \(h_0\) is varied,
all these responses develop pronounced nonmonotonic features over related parameter ranges. Importantly, these sharp features do not require
additional gap closings or pronounced accumulations
of density of states. Instead, they reflect the
concentrated quantum geometry of the reconstructed
bands, weighted by occupations and transition energies.

\begin{figure*}[t]
\centering

    \begin{minipage}[t]{0.42\textwidth}
        \raggedright\textbf{(a)}\\[0.2ex]
        \centering
        \includegraphics[width=\textwidth]{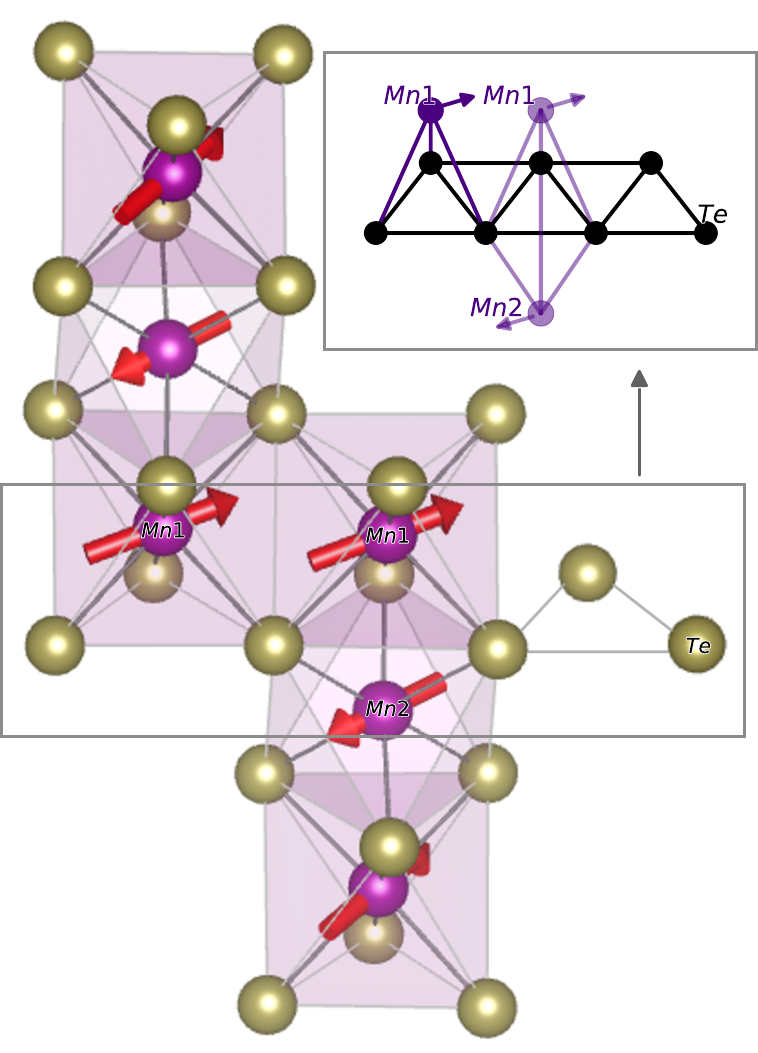}
    \end{minipage}
    \begin{minipage}[t]{0.48\textwidth}
        \raggedright\textbf{(b)}\\[0.2ex]
        \centering
        \includegraphics[width=\textwidth]{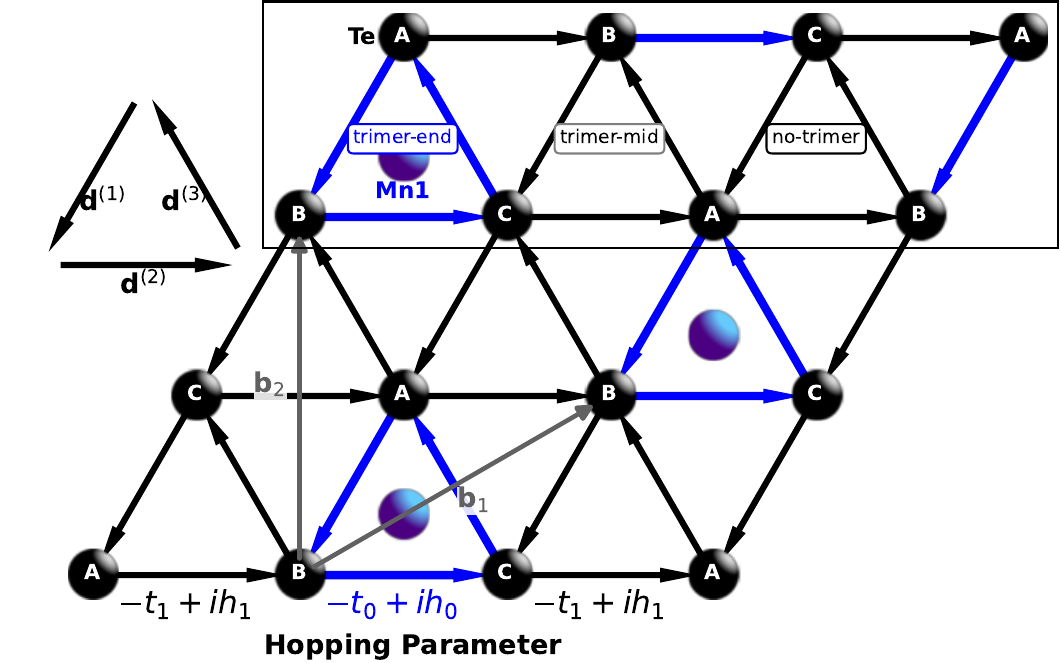}

        \raggedright\textbf{(c)}\\[0.2ex]
        \centering
        \includegraphics[width=0.55\textwidth]{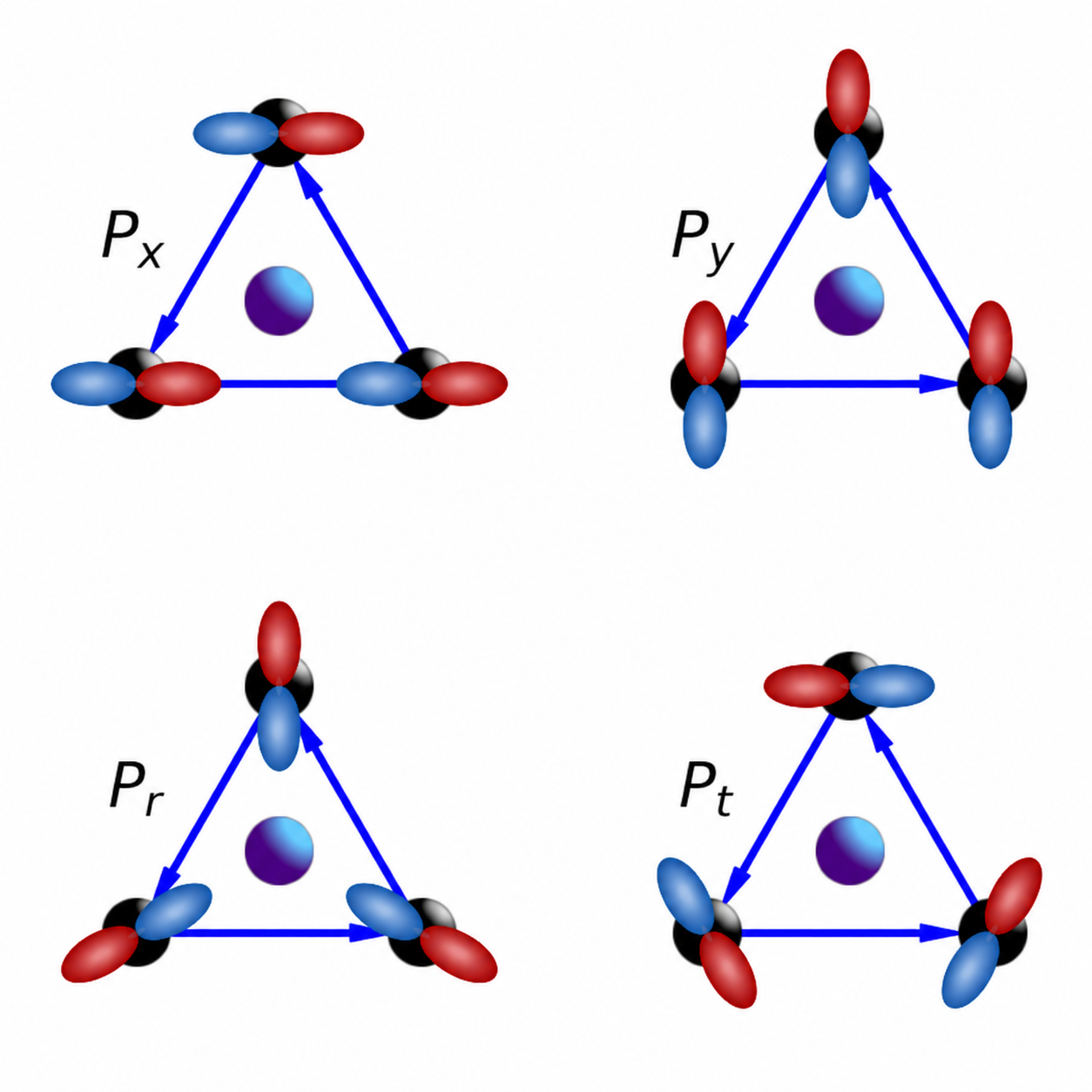}
    \end{minipage}

\caption{
Crystal structure and effective three-site Te \(p_x,p_y\) orbital model for
\(\mathrm{Mn}_3\mathrm{Si}_2\mathrm{Te}_6\).
(a) Three-dimensional crystal structure showing the stacked Mn--Te layers.
Mn$_1$ and Mn$_2$ sites form trimer units and carry ferrimagnetically ordered
Mn \(3d\) moments, providing the magnetic background for the Te-derived
low-energy states.
Within a representative Te plane, the triangular plaquettes fall into three
local Mn environments: a ``trimer-end'' triangle with a single Mn$_1$ adjacent
to the plaquette center, a ``trimer-mid'' triangle with Mn$_1$ and Mn$_2$ on
opposite sides of the plane, and a ``no-trimer'' triangle without a central
adjacent Mn ion.
(b) Effective two-dimensional Te triangular lattice constructed from these
plaquettes.
In the minimal three-site model, bonds of the trimer-end triangles carry
hopping parameters \((t_0,h_0)\), shown in blue, while the remaining
nearest-neighbor bonds carry \((t_1,h_1)\), shown in black.
The bond dependence of the TR-breaking hopping reflects the inequivalent local
magnetic environments: the uncompensated Mn moment adjacent to a trimer-end
triangle motivates a larger \(h_0\), whereas the opposing Mn moments associated
with the trimer-mid environment motivate a weaker \(h_1\).
The arrows define the positive orientation convention for the imaginary
hopping. The Bravais lattice vectors are $b_1,b_2$.
(c) Two orbital bases on a Te triangle: the global Cartesian
\(p_x,p_y\) basis and the co-rotating radial--tangential basis
\(p_r,p_t\), defined relative to the center of the trimer-end triangle.
}
\label{fig:minimal model}
\end{figure*}
\section{ Tight-binding model for Te \(p_x,p_y\) orbitals}
\label{sec:hamiltonian_band}

\subsection{ Te triangular lattice with varying local Mn environments}

We construct a minimal orbital tight-binding model for the in-plane Te degrees
of freedom in \(\mathrm{Mn}_3\mathrm{Si}_2\mathrm{Te}_6\), motivated by the
trimer--honeycomb stacking structure shown in
Fig.~\ref{fig:minimal model}(a).
The model isolates the effects of bond-dependent time-reversal-breaking
hopping within the Te-derived valence sector.

The Te atoms form triangular networks in the \(ab\) plane.
Although the full material is three-dimensional, a representative Te
triangular plane provides a natural setting for a minimal two-dimensional
description.
The Mn moments are ferrimagnetically ordered, and the inequivalent Mn sites
form trimer units.
Motivated by the strong magnetotransport response to fields applied along the
crystallographic \(c\) axis, we encode the influence of the three-dimensional
Mn magnetic environment through the symmetry and bond dependence of effective
in-plane Te--Te hopping amplitudes.

The valence states near the Fermi level have substantial Te \(p\)-orbital
character~\cite{zhang_electronic_2023,bigi_covalency_2023}.
We therefore retain the in-plane Te \((p_x,p_y)\) orbital doublet and focus on
the nearly filled regime, where the low-energy hole excitations reside near
the top of the Te-derived valence manifold.
The spin degree of freedom is projected out in the minimal model, leaving a
single effective spin-polarized Te-derived valence sector coupled to the
ferrimagnetically ordered Mn background.

The three-dimensional Mn stacking gives rise to inequivalent local magnetic
environments for the Te triangles.
As shown in Fig.~\ref{fig:minimal model}(b), we distinguish three types of
up-pointing triangles: a trimer-end triangle with one Mn$_1$ ion above the
plaquette center, a trimer-mid triangle with one Mn$_1$ above and one
oppositely polarized Mn$_2$ below, and a no-trimer triangle with no Mn ion
adjacent to the plaquette center.
These distinct local environments motivate the bond-dependent hopping
structure of the minimal model.

We assign hopping parameters \((t_0,h_0)\) to bonds belonging to the
trimer-end triangles and \((t_1,h_1)\) to all remaining nearest-neighbor
bonds.
Here \(t_{\kappa}\) denotes the real hopping amplitude and \(h_{\kappa}\) the
imaginary time-reversal-breaking component.
The trimer-end plaquettes are adjacent to an uncompensated Mn moment and
therefore motivate assigning the dominant time-reversal-breaking hopping to
their surrounding Te--Te bonds.
By contrast, the trimer-mid environment is more compensated because the Mn
moments above and below the plaquette are oppositely polarized.
The no-trimer and trimer-mid bonds are grouped together in the minimal
two-parameter description, without assuming that their microscopic
environments are identical.

The parameter \(h_0\) phenomenologically encodes the influence of Mn
\(c\)-axis magnetic order on Te electrons, through Te spin-orbit coupling (SOC) strongly samping Mn spins via Mn-Te hybridization. The hybridization also motivates the incorporation of SOC in the minimal model via the non-onsite Te hopping terms which are mediated by Mn sites, thus generating $h_0$.
Though the Mn ordered magnetic moment is noncollinear and ferrimagnetic, here we focus on its effects that arise through the minimal $h_0$ model, which includes only the $c$ component of the magnetization (motivated by the angular-dependent colossal magnetoresistance) and produces a lattice model with zero net flux. Since $h_0$ is proportional to the Mn ordered moments, it can be effectively controlled by any control knob that modifies the ordered moments, including temperature and applied external magnetic field.

\subsection{Hamiltonian construction with \(p_x,p_y\) orbitals }

The triangular-lattice tight-binding Hamiltonian is
\begin{align}
    H=\sum_{\langle r\alpha,r'\beta\rangle}\sum_{\mu\nu}\left[\widetilde{T}^{(\kappa_{\hat{d}})}_{\alpha\beta}{(\hat{d})}\right]^{\mu\nu}{c}_{r,\alpha,\mu}^\dagger {c}_{r',\beta,\nu}+{\rm H.c.}
    \label{eq:real_space_bond_hopping}
\end{align}
Here $r, r'$ and $\alpha,\beta=A,B,C$ are the three site unit cell and sublattice indices, respectively. $\mu,\nu$ represents the two local $p$ orbitals of a Te site. $\langle r\alpha,r'\beta\rangle$ implies that the sum  is restricted such that $r\alpha$ and $r'\beta$ are nearest neighbor lattice points.
$\hat{d}$ represents the unit vector along their separation. The $2\times2$ intersite hopping matrix $\widetilde{T}^{(\kappa_{\hat{d}})}_{\alpha\beta}(\hat{d})$ depends on the local orientations of the $p$ orbitals and the local environment of the bond $\hat{d}$ which is denoted as $\kappa_{\hat d}$. Since the trimer-end triangles are physically distinct from the rest of the triangles, we assign $\kappa_{\hat d}$=0 for the bond of a trimer-end triangle, and $\kappa_{\hat d}$=1 for rest of the bonds.  The hopping matrix can be obtained using the conventional Slater-Koster hopping amplitudes~\cite{slater_simplified_1954}. This is given by
\begin{align}
    \widetilde{T}^{(\kappa_{\hat{d}})}_{\alpha\beta}(\hat{d})=c^{(\kappa_{\hat{d}})}_{\alpha\beta}\mathcal{T}_{\alpha\beta}(\hat{d}).
\end{align}
Here $c_{\alpha\beta}^{(\kappa_{\hat d})}$ is a complex number determining the amplitude of hopping on a bond. This is given by
\begin{align}
    &c^{(\kappa_{\hat{d}})}_{\alpha\beta}=-t_{\kappa_{\hat d}}+i h_{\kappa_{\hat{d}}}\chi_{\alpha\beta}\\
    &\chi_{AB}=\chi_{BC}=\chi_{CA}=+1,
\quad
\chi_{\beta\alpha}=-\chi_{\alpha\beta},
\end{align}
where
$t_{\kappa_{\hat d}}$ and $h$ are real numbers.

The $2\times2$ matrix $\mathcal{T}_{\alpha\beta}(\hat{d})$ is the Slater-Koster matrix whose matrix element  $\mathcal{T}^{\mu\nu}_{\alpha\beta}(\hat{d})$ describes the overlap between the $\mu$ and $\nu$ orbitals at site $\alpha$ and $\beta$, respectively. This  is given by~ \cite{slater_simplified_1954}
\begin{align}
    \mathcal{T}_{\alpha\beta}^{\mu\nu}(\hat{d})=p\delta^{\mu\nu}+(s-p)\hat{d}_\alpha^\mu\hat{d}_\beta^\nu,
    \label{eq:SK_tensor}
\end{align}
where $\hat{d}^{\mu}_{\alpha}$ is the direction cosine of $\hat{d}$ vector along the  local $p$ orbitals denoted by $\mu$  orbital  at $\alpha$  sublattice, and similarly for $\hat{d}^{\nu}_{\beta}$.
$s$ and $p$ are overlap integrals between two $\sigma-$ (parallel to $\hat{d}$) and  $\pi-$ (perpendicular to $\hat{d}$) bonded orbitals, respectively.
Under any  local coordinate transformation of the orbital basis, $R_\alpha$,  the Slater-Koster matrix along a bond transform as a rank-2 tensor,
\begin{equation}
\mathcal T^{p_rp_t}_{\alpha\beta}(\hat{ d})
=
R_\alpha^{\top}
\mathcal T^{p_xp_y}_{\alpha\beta}(\hat{ d})
R_\beta .
\label{eq:SK_local}
\end{equation}

Fourier transforming the Hamiltonian~\ref{eq:real_space_bond_hopping} gives
\begin{equation}
    H=\sum_{ k}\psi_{ k}^\dagger
    \begin{pmatrix}
    0 & T_{AB}( k) & T_{AC}( k)\\
    T_{AB}^{\dagger}( k) & 0 & T_{BC}( k)\\
    T_{AC}^{\dagger}( k) & T_{BC}^{\dagger}( k) & 0
    \end{pmatrix}\psi_{ k}.
\label{eq:Hk_block}
\end{equation}
Here each $T_{\alpha\beta}({ k})$ denotes a $2\times2$ block given by
\begin{equation}
    T_{\alpha\beta}( k)=\sum_{ d\in\mathcal N_{\alpha\beta}}\widetilde T^{(\kappa_{\hat d})}_{\alpha\beta}({\hat d})e^{i k\cdot  d},
\label{eq:Tabk}
\end{equation}
where \(\mathcal N_{\alpha\beta}\) is the set of nearest-neighbor bonds connecting \(\alpha\) and \(\beta\) sublattice.  Eq.~\ref{eq:Hk_block} is written in  the Bloch basis
\begin{equation}
    \psi_{ k}=\left(\vec{c}_{ k,A},\vec{c}_{ k,B},\vec{c}_{ k,C}\right)^{\top}
\end{equation}
where each $\vec{c}_{{ k},\alpha}$ denotes the row vector formed by the two linearly independent $p$ orbitals at sublattice $\alpha$.

\section{Hierarchy of scales generating band structure features}
\label{sec:band_symmetry}

Let us start by discussing the symmetries of the Bloch Hamiltonian in Eq.~\ref{eq:Hk_block}. In the high-symmetry limit $t_0=t_1$ and $h_0=h_1=0$, the model preserves time-reversal symmetry together with the full $D_6$ point group of the triangular lattice, consisting of sixfold rotations about lattice sites and mirror reflections about   a bond ($\mathcal{M}_{||}$)  and its perpendicular  bisector ($\mathcal{M}_\perp$).

Allowing inequivalent real hoppings ($t_0\neq t_1$) while keeping $h_0=h_1=0$ preserves time-reversal symmetry, $\Theta$, but lowers the point-group symmetry. In this case, only the mirror reflections about the bond bisectors  of the trimer-end triangles ($M^0_\perp$) survive to be a symmetry. Turning on finite imaginary hoppings ($h_0,h_1\neq0$) breaks both $\Theta$ and $M^0_\perp$, although their combined operation $M^0_\perp\Theta$ continues to be a symmetry.

In addition to these point-group symmetries, the model possesses a special space-group symmetry corresponding to a threefold rotation about the center of a trimer-end triangle, denoted by $C_3^\triangle$. Equivalently, this symmetry may be represented by two successive  mirror reflections $M^0_\perp$ passing through two vertices of a trimer-end triangle.
Unlike the point-group symmetries discussed above, $C_3^\triangle$ is preserved for arbitrary values of $t_0$, $t_1$, $h_0$, and $h_1$, and forms the central symmetry underlying the analysis presented below. At $\Gamma$, this symmetry decomposes the Hamiltonian into the $O$, $R$, and $L$ sectors (see Sec.~\ref{sec:qbt origin}).

Unless stated otherwise, in the rest of the manuscript, we set $t_0=t_1\equiv t=1$ and $h_1=0$, leaving $h_0$ as the only tuning parameter. The real hopping is therefore uniform throughout the lattice, while time-reversal symmetry is broken only on the trimer-end bonds. This choice is motivated by the magnetic environment, where uncompensated local moments appear only on the trimer-end triangles, whereas the contributions from the surrounding Mn moments cancel on the remaining triangles.

\subsection{Overview: \(h_0\)-controlled band structure reconstruction}

The full six-band spectrum is shown along the high-symmetry directions in
Appendix~\ref{appendix:full band structure}. For the representative
Slater--Koster parameters considered there, the feature relevant to the
nearly filled regime is the quadratic touching of the two highest bands at
\(\Gamma\) in the time-reversal-symmetric limit. Since the response
calculations below are performed near full filling, with the chemical
potential lying in this upper-band manifold, we focus on the field-induced
reconstruction in the vicinity of \(\Gamma\).

\begin{figure*}[!t]
\centering

\begin{minipage}[t]{0.17\textwidth}
    \vspace{0pt}
    \centering

    \makebox[\linewidth][l]{\textbf{(a)}}\par
    \vspace{-0.5ex}

    \includegraphics[width=\linewidth]
    {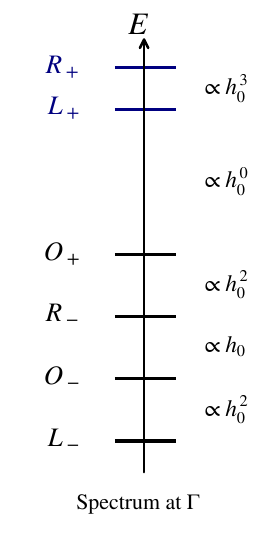}\par

    \vspace{0.5ex}

    \makebox[\linewidth][l]{\textbf{(b)}}\par
    \vspace{-0.5ex}

    \includegraphics[width=0.90\linewidth]
    {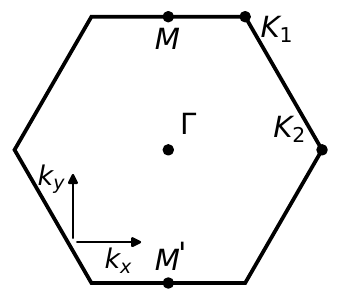}

\end{minipage}
\hfill
\begin{minipage}[t]{0.36\textwidth}
    \vspace{0pt}
    \centering

    \makebox[\linewidth][l]{\textbf{(c)}}\par
    \vspace{-0.5ex}

    \includegraphics[width=\linewidth]
    {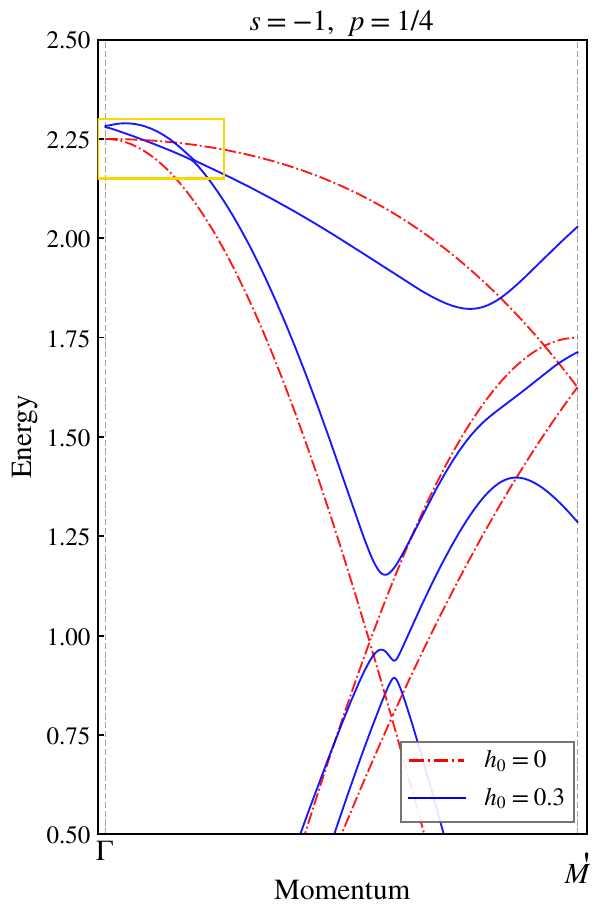}

\end{minipage}
\hfill
\begin{minipage}[t]{0.44\textwidth}
    \vspace{0pt}
    \centering

    \makebox[\linewidth][l]{\textbf{(d)}}\par
    \vspace{-0.5ex}

    \includegraphics[width=\linewidth]
    {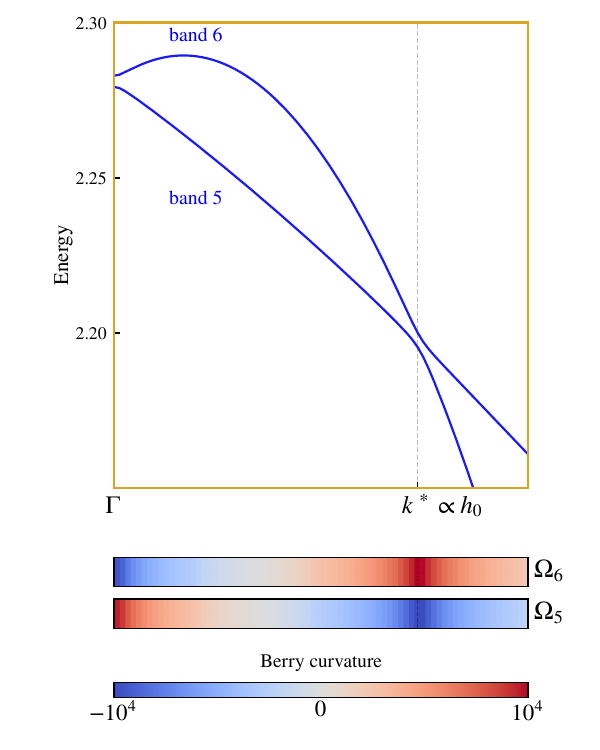}

\end{minipage}

\par\vspace{0.3ex}

\begin{minipage}[t]{0.54\textwidth}
    \vspace{0pt}
    \centering

    \makebox[\linewidth][l]{\makebox[0.53\linewidth][l]{\textbf{(e)}}\textbf{(f)}}\par

    \vspace{-0.3ex}

    \includegraphics[width=\linewidth]
    {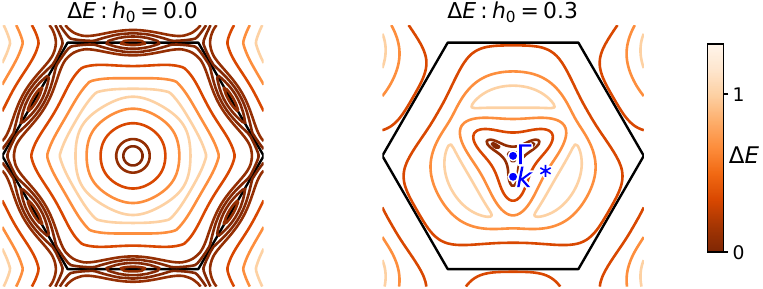}

\end{minipage}
\hfill
\begin{minipage}[t]{0.44\textwidth}
    \vspace{0pt}
    \centering

    \makebox[\linewidth][l]{\textbf{(g)}}\par

    \vspace{2ex}

    \includegraphics[width=\linewidth]
    {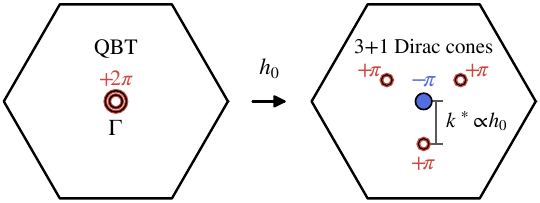}

\end{minipage}

\vspace{0.2ex}
\caption{
Time-reversal-breaking reconstruction of the $\Gamma$-point quadratic band touching (QBT).
(a) Evolution of the $\Gamma$-point energy levels in the $O$, $R$, and $L$ sectors, classified by their $C_3^{\triangle}$ eigenvalues, as the time-reversal-breaking hopping $h_0$ is introduced.
The splitting of the highest chiral doublet ($R_+$ and $L_+$) first appears at cubic order in $h_0$, whereas the lower levels exhibit linear- or quadratic-order energy corrections.
(b) Brillouin zone showing the high-symmetry points and the $\Gamma$--$M'$ momentum path used in the band calculations.
(c) Band dispersions along $\Gamma$--$M'$ in the absence ($h_0=0$) and presence ($h_0=0.3$) of time-reversal-breaking hopping. The highlighted region is magnified in (d).
(d) Enlarged band dispersions near $\Gamma$ and the satellite momentum $\mathbf{k}^{\ast}$, together with the corresponding Berry curvature of the two highest bands (bands 5 and 6).
The original QBT is reconstructed into central and satellite massive-Dirac regions, whose Berry curvatures have opposite signs within each band.
(e,f) Momentum-space contours of the direct band gap $\Delta_{56}(\mathbf{k})=E_6(\mathbf{k})-E_5(\mathbf{k})$ for (e) $h_0=0$ and (f) $h_0=0.3$.
While the unperturbed system hosts a QBT at $\Gamma$, finite $h_0$ produces a reconstructed gap structure characterized by one central and three symmetry-related satellite massive-Dirac regions.
(g) Schematic illustration of the associated redistribution of Berry flux between the central and satellite regions, highlighting their opposite contributions to the Berry curvature.
}

\label{fig:band structure}

\end{figure*}

The \(\Gamma\)-point states can be organized into three
\(C_3^{\bigtriangleup}\) angular-momentum sectors, denoted by \(O\), \(R\),
and \(L\). The two eigenstates within each sector are labeled by \(\pm\),
ordered by energy within that sector.
Fig.~\ref{fig:band structure}(c) shows representative dispersions along a \(\Gamma\)--\(M'\) direction, while the full high-symmetry path is presented in Appendix~\ref{appendix:full band structure}.

Three key features emerge.

(i) \emph{Quadratic band touching at \(h_0=0\).}
At \(h_0=0\), the spectrum at \(\Gamma\) consists of one doubly degenerate and one fourfold-degenerate level, with vanishing band velocity. As a result, the \(\Gamma\) point hosts a symmetry-protected quadratic band touching (QBT).

(ii) \emph{Hierarchy of energy scales induced by \(h_0\).}
For small $h_0$, the six $\Gamma$-point levels
are ordered as
\begin{equation}
E_{R_+}>E_{L_+}>E_{O_+}>E_{R_-}>E_{O_-}>E_{L_-}.
\label{eq:gamma_ordering}
\end{equation}
The corresponding splittings follow the hierarchy
\begin{align}
E_{R_+}-E_{L_+} &\sim h_0^3, \nonumber\\
E_{O_+}-E_{R_-} &\sim h_0^2, \nonumber\\
E_{R_-}-E_{O_-} &\sim h_0, \nonumber\\
E_{O_-}-E_{L_-} &\sim h_0^2 .
\label{eq:gamma_scaling}
\end{align}
In particular, the highest-energy doublet acquires an unconventional cubic mass \(m\propto h_0^3\), while lower-energy states split at quadratic and linear orders.

(iii) \emph{Splitting of the QBT into Dirac cones.}
A finite \(h_0\) destabilizes the quadratic band touching and reconstructs it into four Dirac cones: one remains pinned at \(\Gamma\), while three additional cones appear at momenta \(\mathbf{k}^{\ast}\) along symmetry-related \(\Gamma\)--\(M'\) directions, as shown in Fig.~\ref{fig:band structure}(b,c). Concomitantly, the global band maximum shifts away from \(\Gamma\), producing Fermi pockets.

\subsection{\label{sec:qbt origin}Symmetry origin of quadratic band touching at \(h_0=h_1=0\)}

To argue for the QBT at $h=0$, it is convenient to use the $C_3^\triangle$ angular momentum basis.
This basis becomes transparent if the  orbitals are represented in the local $(p_r,p_t)$ basis as shown in Fig.~\ref{fig:minimal model}(c), since these orbitals co-rotate under the $C_3^\triangle$. Starting from the global Cartesian basis $(p_x,p_y)$, the local basis is obtained through
\begin{align}
\bigl(|p_r\rangle,|p_t\rangle\bigr)_\alpha
=\bigl(|p_x\rangle,|p_y\rangle\bigr)_\alpha R_\alpha,
\quad
R_\alpha\equiv  e^{-i(\theta_\alpha+\pi/2)\sigma_y}.
\label{eq:local_rotation}
\end{align}
Here $\theta_\alpha=2\pi n_{\alpha}/3$ with $n_{A,B,C}=0,1,2$.
The shift by \(\pi/2\) in $R_\alpha$ fixes the tangential direction and ties the local frame to the trimer-end triangle in Fig.~\ref{fig:minimal model}(c).
This co-rotating basis absorbs the rotation of the local orbitals under \(C_3^{\bigtriangleup}\), therefore, it acts as
\begin{equation}
\hat C_3^{\bigtriangleup}
\;\xrightarrow{(A,B,C)\otimes(p_r,p_t)}\;
P\otimes I_{\rm orb},
\label{eq:C3_up_main}
\end{equation}
where the permutation operator $P$ gives a cycle  \(A\to B\to C\to A\).

Let \(\omega=e^{i2\pi/3}\), and denote the sublattices by
\(\alpha_0=A\), \(\alpha_1=B\), and \(\alpha_2=C\). For each local orbital
\(p_\mu\in\{p_r,p_t\}\), the angular momentum states can be constructed as
\begin{equation}
    |p_\mu,\ell\rangle=\frac{1}{\sqrt{3}}\sum_{n=0}^{2}\omega^{\ell\cdot n}\,|\alpha_n:p_\mu\rangle,\quad\ell=0,+1,-1.
\label{eq:C3_eigenstates_compact}
\end{equation}
These states transform as
\begin{equation}
\hat C_3^{\bigtriangleup}|p_\mu,\ell\rangle
=
\omega^{-\ell} |p_\mu,\ell\rangle .
\label{eq:C3_eigenvalue_compact}
\end{equation}
We label the three angular-momentum sectors as
\begin{equation}
O:\ \ell=0,\quad
R:\ \ell=-1,\quad
L:\ \ell=+1 .
\label{eq:sublattice}
\end{equation}
Thus \(R\) corresponds to the sublattice phase pattern
\((1,\omega^2,\omega)\), while \(L\) corresponds to \((1,\omega,\omega^2)\).
In this basis, the \(\Gamma\)-point Hamiltonian takes the block-diagonal form
\begin{align}
H(\Gamma)= \mathrm{diag}(H_O,H_R,H_L).
\label{eq:Gamma_block_main}
\end{align}
In the limit $h_0=h_1=0$, the TR symmetry and $M_\perp^0$ impose the constraint that
\begin{align}
    \Theta:&~~H_L= H_R^*,\\
    M^0_\perp:&~~ H_L= H_R
\end{align}
which further implies the two chiral $R$ and $L$ sectors are degenerate at $\Gamma$ point. Indeed we numerically find, the spectrum consists of two doubly degenerate and two nondegenerate states for generic values of $t_0-t_1$:
\begin{align}
    E_{R_+}=E_{L_+}, \quad E_{R_-}=E_{L_-}, \quad E_{O_+},\quad E_{O_-}.
\label{eq:Gamma_degeneracy_main}
\end{align}
For the special case of $t_0=t_1$, the lower energy levels merge to show  an enhanced fourfold degeneracy:
\begin{align}
    E_{R_-}=E_{L_-}= E_{O_+}= E_{O_-}.
\end{align}
The two states $|R^{(0)}_+\rangle$ and $|L^{(0)}_+\rangle$ with energies $E_{R_+}$ and $E_{L+}$, respectively, form the highest energy doublet which participate in the low energy excitations around the chemical potential set by the almost fully filled electrons. Note that we here use notation where the sublattice part of the wavefunction is denoted by $\ell$ as in Eq~\ref{eq:sublattice},  and the superscript ``0'' denotes that the orbital part is defined by the Hamiltonian at zero field $h_0=0$.  The explicit expressions including the orbital part Hamiltonian is given in Appendix~\ref{appendix:block-diagnolizing H gamma}.

Focusing on this doubly degenerate manifold, we find symmetry further constrains the low energy excitation spectra about the $\Gamma$ point. Defining Pauli matrices in this manifold as
\begin{align}
    \sigma_z=|R^{(0)}_+\rangle\langle R^{(0)}_+|-|L^{(0)}_+\rangle\langle L^{(0)}_+|,~~
    \sigma_+=|R^{(0)}_+\rangle\langle L^{(0)}_+|,
\end{align}
under TR symmetry they transform as
\begin{align}
    \Theta: \quad |L^{(0)}_+\rangle\leftrightarrow |R^{(0)}_+\rangle ,\quad
    \sigma_z &\rightarrow -\sigma_z,
    \quad
    \sigma_{\pm}\rightarrow \sigma_{\mp}.
\end{align}
This symmetry operation is generated via  $\Theta=\sigma_x K$ which gives $\Theta^2=+1$, so  two states form a non-Kramers doublet. Due to this constraint, the  linear $q_x \sigma_x+q_y \sigma_y$  term is not allowed (although it is allowed by $C_3^\triangle$) in the low energy, restricting the Dirac velocity to be zero around the $\Gamma$ point. The leading terms in the low energy then come from the terms quadratic in momentum whose structure is further constrained by the $C_3^\triangle$ symmetry. Noting that $\{\sigma_x,\sigma_y\}$  forms  $E$  representation under $C_3^\triangle$ the  coupling term can be written as
\begin{align}
    H_{\rm QBT}(q)=uq^2 \left(e^{i2\theta}\sigma_+ + {\rm H.c.}\right)
    \label{eq_qbt}
\end{align}
where $\theta=\tan^{-1}(q_y/q_x)$. This gives the QBT as described in the previous section. QBT are not broken as long as  $\Theta$ and $M_\perp^0$ is not violated. This is precisely what the inner-triangle time-reversal-breaking
hopping \(h_0\) accomplishes.

For the non-Kramers doublet considered here, time-reversal symmetry forbids the linear momentum coupling even when the real hoppings lower \(C_6\) to \(C_3\). Once time-reversal symmetry is broken, this coupling becomes allowed, as discussed below.

\subsection{Mass generation: wavefunction-induced linear order cancellation}

Having established the symmetry-protected QBT in the \(h_0=h_1=0\) reference limit (for generic $t_0, t_1$ model), we now study the fate of the QBT turning on the time-reversal breaking terms.

\subsubsection{$t_0=t_1$}

First in the full $D_6$ symmetric limit of $t_0=t_1$, introducing uniform field of $h_0=h_1$ breaks $C_6$ symmetry, but preserves the combination  $C_6\Theta$. Since under $C_6\Theta:~R\leftrightarrow L$, the degeneracy of the highest $\Gamma-$point doublet cannot be lifted. Necessarily inequivalent $h_0\neq h_1$ TR breaking hopping is required to split the degeneracy.

Considering the most simplified inequivalent hopping of $h_0\neq h_1=0$, we now proceed to find the form of the splitting term. Note that although a fixed nonzero \(h_0\) breaks time-reversal symmetry, the family of Hamiltonians satisfies the covariance relation
\begin{align}
    \Theta H(h_0, q)\Theta^{-1}=H(-h_0,- q).
    \label{eq:TR_covariance_h0}
\end{align}
After removing a constant energy shift, this constraint gives rise to an effective mass term
\begin{align}
    H_{\rm mass}=m(h_0)\sigma_z,
\end{align}
where $m(h_0)$ satisfies
\begin{align}
    m(-h_0)=-m(h_0).
    \label{eq:mass_odd}
\end{align}
All even-order polynomials do not appear. Among the odd $h_0$ terms,   a linear mass term further does not  appear which we now argue from the structure of the low energy wavefunction.

To see that the linear term vanishes, it is most direct to go back to the $(p_x,p_y)$ orbital basis. We denote the real (TR symmetric) and imaginary (TR broken) hopping part of the Hamiltonian  as  $H_t$ and \(H_{h_0}\), respectively.
In the absence of TR broken terms, the highest doublet in the spectra of $H_t$ forms the effective low energy manifold at  nearly fully filled limit which we denote as \(\{|R_+^{(0)}\rangle,|L_+^{(0)}\rangle\}\). We now evaluate the first-order perturbative correction of these states.

First, note that in $t_0=t_1$  uniform real-hopping limit, the three-site unit cell is an enlarged description of an underlying \(1\times1\) triangular lattice. In a conventional folding problem, the translation-symmetric state often appears as the lowest energy state. In the present model, however, the relevant hopping signs are opposite:
we use \(t=1\) in the bond amplitude \(-t\), and the dominant Slater--Koster parameter is \(s=-1\). With this convention, the \(1\times1\)-translation symmetric states occur at the top of the \(\Gamma\)-point spectrum. Therefore, $\{|R_+^{(0)}\rangle, |L_+^{(0)}\rangle\}$ states arising from  the highest doublet have equal amplitudes on the three sublattices.

For degenerate perturbation theory, we choose the orbital basis that diagonalizes the $C_3^\bigtriangleup$ rotation. Note that in the Cartesian orbital basis \((p_x,p_y)\), the  in-plane orbital rotation is represented by $R_{\rm orb}(\vartheta)=e^{-i\vartheta\sigma_y}$.  So the rotation eigenvectors are therefore
\begin{equation}
u_R=
\frac{1}{\sqrt{2}}
\begin{pmatrix}
1\\
-i
\end{pmatrix},
\quad
u_L=
\frac{1}{\sqrt{2}}
\begin{pmatrix}
1\\
+i
\end{pmatrix}.
\end{equation}
Stacking these orbital spinors uniformly over the sublattice components then gives the symmetry-adapted representation of the $\{|R^{(0)}_+\rangle,|L_+^{(0)}\rangle\}$ states in the Cartesian basis
\begin{equation}
|R_+^{(0)}\rangle
=
\frac{1}{\sqrt{3}}
\begin{pmatrix}
u_R\\
u_R\\
u_R
\end{pmatrix}
\end{equation}
and
\begin{equation}
|L_+^{(0)}\rangle
=
\frac{1}{\sqrt{3}}
\begin{pmatrix}
u_L\\
u_L\\
u_L
\end{pmatrix}.
\end{equation}

\begin{figure}[t]
    \centering
    \includegraphics[width=1.1\columnwidth]
    {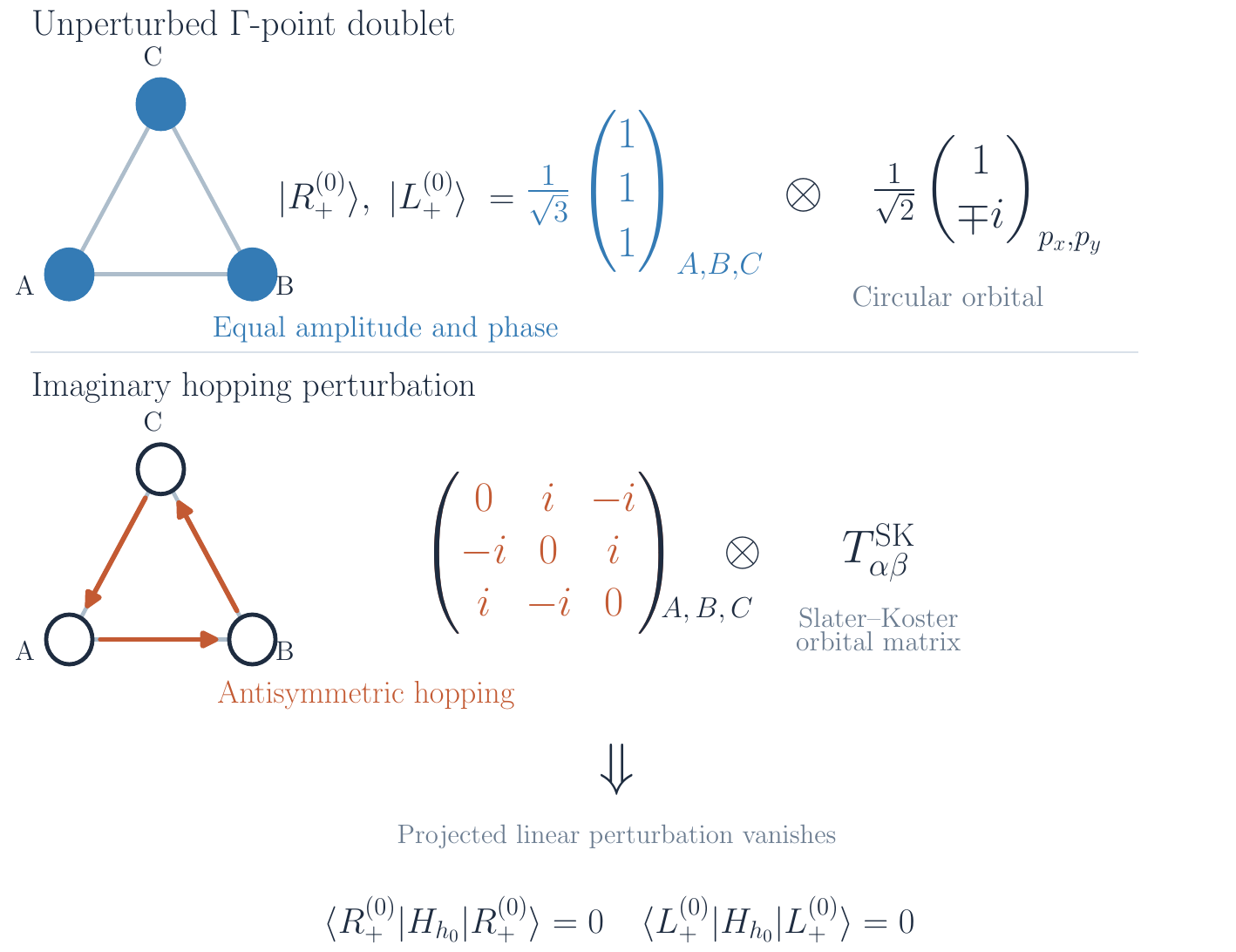}
    \caption{
    Schematic illustration of the generic $k=0$ wavefunction-induced
    cancellation of the $h_0$-linear mass term.
    The unperturbed $\Gamma$-point doublet wavefunction has equal
 amplitude, including phase, on each of the three sublattices, and is a product state with the orbital spinor in the Cartesian basis (which is circularly polarized though this does not enter the cancellation).
    The imaginary hopping perturbation is antisymmetric in this basis (due to Hermiticity) and thus
    gives vanishing diagonal matrix elements
    in each these states. Together with the $C_3$ symmetry this mechanism eliminates the $h_0$-linear mass term.
    }
    \label{fig:linear_cancellation}
\end{figure}

In the ordered basis
\(\{|R_+^{(0)}\rangle,|L_+^{(0)}\rangle\}\), the projected linear perturbation is
\begin{equation}
P_+H_{h_0}P_+
=
\begin{pmatrix}
\langle R_+^{(0)}|H_{h_0}|R_+^{(0)}\rangle
&
\langle R_+^{(0)}|H_{h_0}|L_+^{(0)}\rangle
\\
\langle L_+^{(0)}|H_{h_0}|R_+^{(0)}\rangle
&
\langle L_+^{(0)}|H_{h_0}|L_+^{(0)}\rangle
\end{pmatrix}.
\end{equation}
We first evaluate the diagonal matrix elements in the real-space Cartesian
basis.  Write the \(h_0\)-linear perturbation in sublattice block form as
\begin{equation}
H_{h_0}
=
\begin{pmatrix}
0&H_{AB}&H_{AC}^{\dagger}\\
H_{AB}^{\dagger}&0&H_{BC}\\
H_{AC}&H_{BC}^{\dagger}&0
\end{pmatrix},
\label{eq:Hh0_cartesian_blocks}
\end{equation}
where \(H_{AB},H_{AC},H_{BC}\) are \(2\times2\) orbital hopping matrices
associated with the three oriented bonds.
For a primitive-\(\Gamma\) state with identical orbital spinors on the three
sublattices,
\begin{equation}
|\Psi_u\rangle
=
\frac{1}{\sqrt3}
\begin{pmatrix}
u\\u\\u
\end{pmatrix},
\label{eq:uniform_cartesian_state}
\end{equation}
direct matrix multiplication gives
\begin{align} \langle &\Psi_u|H_{h_0}|\Psi_u\rangle = \frac{1}{3} \begin{pmatrix} u^\dagger&u^\dagger&u^\dagger \end{pmatrix} \begin{pmatrix} H_{AB}u+H_{AC}^\dagger u\\ H_{AB}^\dagger u+H_{BC}u\\ H_{AC}u+H_{BC}^\dagger u \end{pmatrix} \nonumber\\ &= \frac{1}{3} u^\dagger \left( H_{AB}+H_{AC}+H_{BC}+H_{AB}^\dagger+H_{AC}^\dagger+H_{BC}^\dagger \right) u \nonumber\\ &= \frac{2}{3} \mathrm{Re}\, u^\dagger \left( H_{AB}+H_{AC}+H_{BC} \right) u . \label{eq:uniform_projection_cartesian} \end{align}
This form shows the two required ingredients directly.  First, the
primitive-\(\Gamma\) state has the same orbital spinor \(u\) on all three
sublattices, so a bond and its reverse contain the same scalar matrix element
with opposite orientation.  If the spinors on the two ends were different,
one would instead obtain terms such as
\(u_A^\dagger H_{AB}u_B\) and
\(u_B^\dagger H_{AB}^\dagger u_A\), which need not cancel.  Second, for the
oriented imaginary hopping \(H_{h_0}\), the corresponding bond amplitudes are
purely imaginary for the circular orbital spinors \(u_R\) and \(u_L\).  Hence
each bond-pair contributes zero to the real energy shift:
\begin{equation}
\mathrm{Re}\,
u_{R}^{\dagger}H_{\alpha\beta}u_{R}=0,
\quad
\mathrm{Re}\,
u_{L}^{\dagger}H_{\alpha\beta}u_{L}=0.
\end{equation}
where $(\alpha\beta=AB,AC,BC)$. Therefore
\begin{equation}
\langle R_+^{(0)}|H_{h_0}|R_+^{(0)}\rangle
=
\langle L_+^{(0)}|H_{h_0}|L_+^{(0)}\rangle
=
0.
\label{eq:diagonal_h0_zero_cartesian}
\end{equation}

The off-diagonal matrix elements vanish by the $C_3^\bigtriangleup$ selection rule. The perturbation \(H_{h_0}\) respects
the physical \(C_3^{\bigtriangleup}\) symmetry.  The states \(|R_+^{(0)}\rangle\) and \(|L_+^{(0)}\rangle\) have different \(C_3^\triangle\) eigenvalues.
\begin{equation}
C_3^{\bigtriangleup}|R_+^{(0)}\rangle
=
\omega|R_+^{(0)}\rangle,
\quad
C_3^{\bigtriangleup}|L_+^{(0)}\rangle
=
\omega^{-1} |L_+^{(0)}\rangle .
\end{equation}
A \(C_3^{\bigtriangleup}\)-symmetric perturbation cannot connect states with
different \(C_3^{\bigtriangleup}\) eigenvalues.  Therefore
\begin{equation}
\langle R_+^{(0)}|H_{h_0}|L_+^{(0)}\rangle=0,
\quad
\langle L_+^{(0)}|H_{h_0}|R_+^{(0)}\rangle=0.
\end{equation}

Combining the diagonal and off-diagonal results, we obtain the destruction of the linear term,
\begin{equation}
P_+H_{h_0}P_+
=
0.
\label{eq:linear_projected_zero}
\end{equation}
The wavefunction-induced cancellation, together with
$C_3^\triangle$ symmetry and time-reversal covariance,
leads to cubic mass scaling at $\Gamma$.

This result extends to the satellite Dirac cones which will be discussed in the next section. We find that they
 exhibit the same leading-order $h_0$ mass term, due to their wavefunction's proximity to the $k=0$ wavefunction
as derived in Appendix~\ref{app:satellite_mass}.

\subsubsection{$t_0\neq t_1$}

In this limit, $C_6$ is already broken by the real hoppings~
\footnote{
This $t_0\neq t_1$, $h_0=h_1=0$ limit is closely related to the three-site Te-orbital
construction of Seo \textit{et al.}~\cite{seo_colossal_2021}, where $C_6$ is broken down to $C_3$ by anisotropy in purely-real hopping: the resulting low-energy 3-site triangular lattice is the same even though its interpretation in terms of Mn$_3$Si$_2$Te$_6$ trimers is different.
However, the $k=k^*$ QBT reconstruction enabled by $C_6\rightarrow C_3$ requires TRB to be included at the lattice level, via $h_0$, rather than at the low-energy $k=0$  theory~\cite{seo_colossal_2021}.
},
so even the uniform imaginary hopping $h_0=h_1=h$ can lift the $k=0$ degeneracy.
 The detailed \(\Gamma\)-point calculation shows
\begin{align}
  E_{R,+}-E_{L,+}\sim\frac{(t_0-t_1)^2}{(t_0+2t_1)^2}\,h,
\end{align}
so the upper chiral splitting is governed by the real-bond anisotropy and
vanishes exactly at \(t_0=t_1\).

By contrast, the lower chiral splitting remains
linear in \(h\),
\[
E_{R,-}-E_{L,-}\sim h,
\]
while the remaining lower-manifold separations are controlled mainly by \(|t_0-t_1|\).

\subsection{Field-induced reconstruction of the quadratic band touching}

We now include the momentum-dependent terms allowed
by $C_3^\bigtriangleup$ after time-reversal symmetry
is broken.

Note that once TR is broken, the non-Kramers doublet can linearly couple to  momenta
\begin{equation}
H_{\rm lin}
=
f(h_0,h_1)q e^{-i\theta}\sigma_+
+\mathrm{H.c.}
\end{equation}
The $C_3^\triangle$ symmetry fixes the angular structure of this term
but does not require its coefficient to be zero; additional
symmetries may further constrain $f$. Time-reversal covariance,
\(
\Theta H(h_0,h_1,\mathbf q)\Theta^{-1}
=
H(-h_0,-h_1,-\mathbf q)
\),
requires
\begin{align}
    f(-h_0,-h_1)=-f(h_0,h_1).
\end{align}
For $t_0=t_1=1$, $h_1=0$, $s=-1$, and $p=0$, Brillouin--Wigner perturbation theory gives
\begin{align}
    f(h_0,0)
    =
    \frac{h_0}{\sqrt{3}}e^{i\pi/6},
\end{align}
as derived in Appendix~\ref{appendix:Brillouin Wigner perturbation}.

Combining this linear reconstruction with the cubic mass derived in the
previous subsection gives the low-energy structure
\begin{align}
    H_{\rm eff}(\mathbf q)
    =
    \epsilon(\mathbf q,h_0) I
    &+
    m(h_0)\sigma_z
     +
    \left[
    u q^2 e^{2i\theta}
    +
    f(h_0,0)q e^{-i\theta}
    \right]\sigma_+ \notag  \\
   & \ \ \  +{\rm H.c.},
    \quad
    m(h_0)\propto h_0^3 .
\end{align}
The competition between the $q^2$ and $h_0q$ terms reconstructs the
QBT on a momentum scale
\begin{align}
    q_*\sim h_0.
\end{align}
Neglecting the parametrically smaller cubic mass, the off-diagonal
coupling has four zeros: one at $\Gamma$ and three related by
$C_3^\triangle$. For the same parameters, their locations are
\begin{align}
    q_*=\frac{2h_0}{\sqrt{3}},
    \quad
    \theta=-\frac{\pi}{2},\,
    \frac{\pi}{6},\,
    \frac{5\pi}{6}.
\end{align}
These are the four Dirac cones arising from the $h_0$ induced reconstruction of QBT. The central cone carries winding $-1$, while each displaced cone carries
winding $+1$, preserving the total winding $+2$ of the original QBT.
Equivalently, the associated Berry flux is redistributed as
$-\pi+3\pi=2\pi$.

The reconstructed cones are separated by
$q_*\sim h_0$, while their mass scales as $m\sim h_0^3$.
Within the corresponding two-band massive-Dirac description, both the
Berry curvature and quantum metric vary on the momentum scale set by
\(|m|/v_D\). The characteristic width of the reconstructed
quantum-geometric structure therefore scales as
\begin{align}
    \delta q_{\rm QG}
    \sim
    \frac{|m|}{v_D}
    \sim h_0^2 ,
\end{align}
so that
\begin{align}
    \frac{\delta q_{\rm QG}}{q_*}\sim h_0 .
\end{align}

Thus the QBT is reconstructed already at linear order in the
time-reversal-breaking hopping, while the reconstructed Dirac cones are
gapped only at cubic order. Since
\(\delta q_{\rm QG}/q_*\sim h_0\to0\) in the weak-\(h_0\) limit, the
Berry-curvature and quantum-metric structures around each Dirac region
become parametrically narrower than the separation between the reconstructed
cones. We refer to this scale separation as the parametric pinching of
quantum geometry. In the antisymmetric sector, it produces the sharply
localized Berry-curvature features discussed above, while the symmetric
sector exhibits the corresponding concentration of the quantum metric.

\begin{figure*}[!t]
    \centering

    \begin{minipage}[t]{0.7\textwidth}
        \raggedright
        \textbf{(a)}
        \par\vspace{0.4ex}
        \centering
        \includegraphics[width=\linewidth]{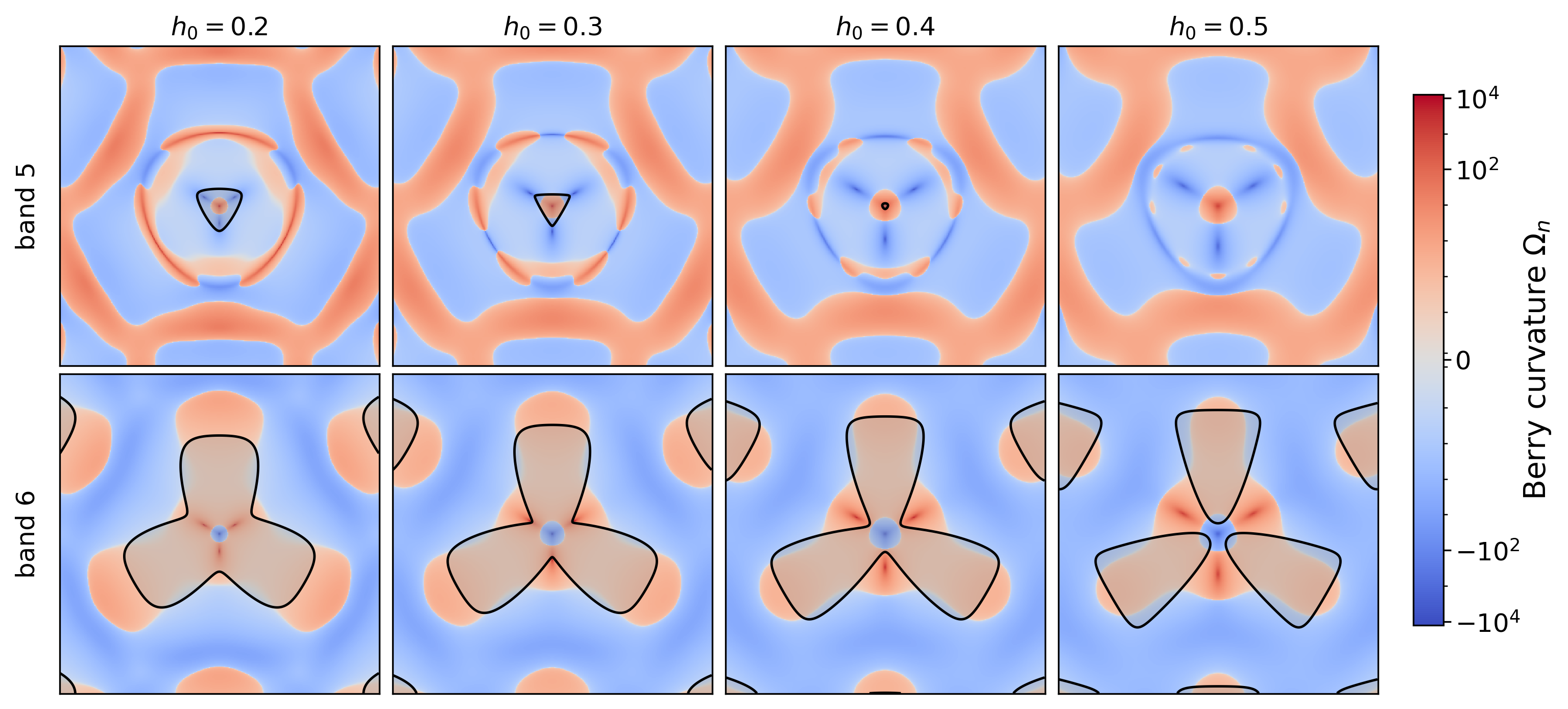}
    \end{minipage}

    \vspace{-0.8ex}

    \begin{minipage}[t]{0.7\textwidth}
        \raggedright
        \textbf{(b)}
        \par\vspace{0.4ex}
        \centering
        \includegraphics[width=\linewidth]{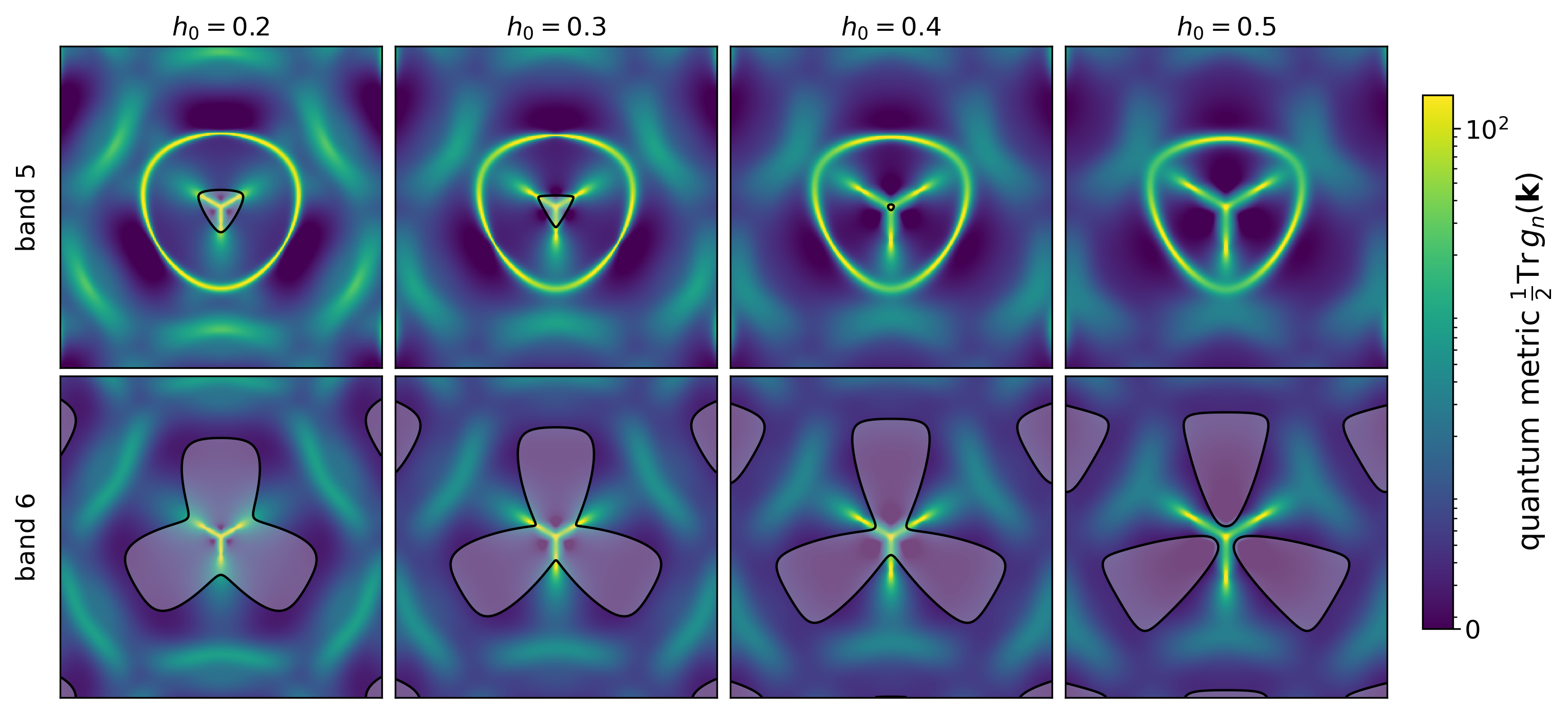}
    \end{minipage}

    \vspace{-0.5ex}

    \caption{
    Momentum-space quantum geometry pinch points induced by
    time-reversal-breaking hopping \(h_0\).
    (a) Berry curvature \(\Omega_n(\mathbf{k})\) of the two highest bands
    (bands 5 and 6) for \(-p/s=0.25\) at representative values
    \(h_0/t_0=0.2,0.3,0.4,0.5\).
    Black contours mark the Fermi surfaces at filling \(n=0.95\), and the
    shaded regions denote the unoccupied hole pockets.
    The Berry curvature becomes strongly concentrated near the central and
    three symmetry-related satellite massive-Dirac regions.
    (b) Polarization-averaged longitudinal quantum metric
    \(g_L^n(\mathbf{k})
    =\tfrac{1}{2}\operatorname{Tr}g_n(\mathbf{k})\)
    for the same bands and parameters.
    The symmetric quantum geometry develops concentrated structures at the
    same reconstructed Dirac regions.
    }

    \label{fig:3}

\end{figure*}

\section{Response functions and nonmonotonicity in $h_0$ from quantum geometry pinch points}
\label{sec:trb_results}

\begin{figure*}[t!]
    \centering

    \setlength{\tabcolsep}{0pt}

    \begin{tabular}{@{}c@{\hspace{0.020\textwidth}}c@{}}

        \begin{minipage}[t]{0.455\textwidth}
            \raggedright
            \textbf{(a)}
            \par\vspace{0.4ex}
            \centering
            \includegraphics[width=\linewidth]{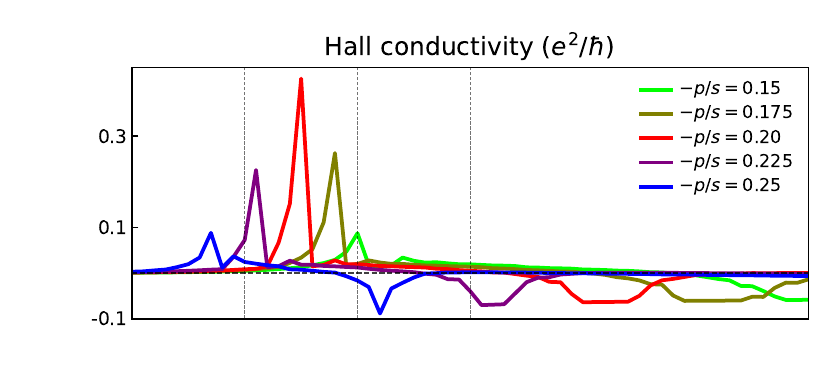}
        \end{minipage}
        &
        \begin{minipage}[t]{0.455\textwidth}
            \raggedright
            \textbf{(b)}
            \par\vspace{0.4ex}
            \centering
            \includegraphics[width=\linewidth]{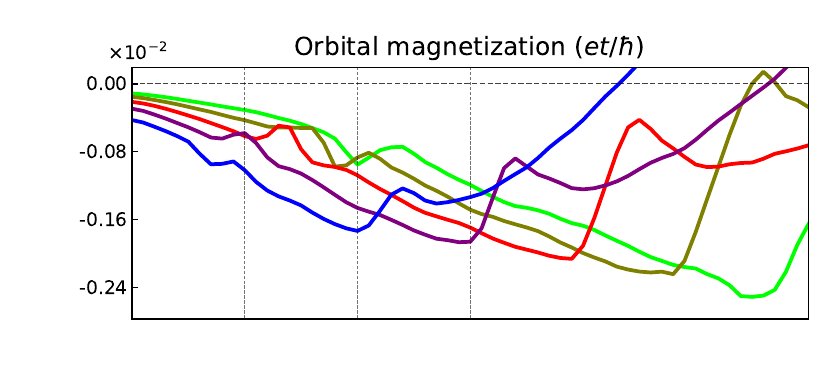}
        \end{minipage}

        \\[-0.5ex]

        \begin{minipage}[t]{0.455\textwidth}
            \raggedright
            \textbf{(c)}
            \par\vspace{0.4ex}
            \centering
            \includegraphics[width=\linewidth]{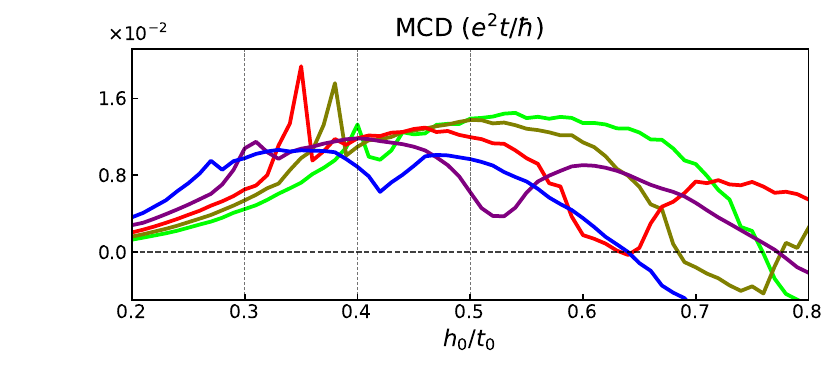}
        \end{minipage}
        &
        \begin{minipage}[t]{0.455\textwidth}
            \raggedright
            \textbf{(d)}
            \par\vspace{0.4ex}
            \centering
            \includegraphics[width=\linewidth]{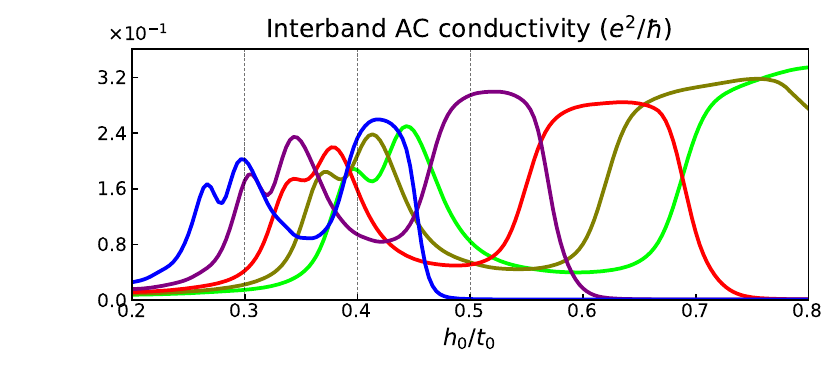}
        \end{minipage}

    \end{tabular}

    \vspace{-0.5ex}

    \caption{
    Response functions associated with
    the reconstructed quantum geometry as a function of
    time-reversal-breaking hopping \(h_0\). Here
    \(s\equiv V_{pp\sigma}=-1\) is fixed and
    \(p\equiv V_{pp\pi}=0.15,0.175,0.20,0.225,0.25\) is varied.
    The legend uses the positive parameter ratio \(-p/s=p\). k-space mesh size is 200 times 200 here.
    (a) Anomalous Hall conductivity and
    (b) orbital magnetization
    as functions of \(h_0/t_0\) for these values of \(-p/s\).
    (c) Integrated magnetic circular-dichroism (MCD) weight
    over the same parameter range.
    The Hall conductivity, orbital magnetization, and integrated MCD
    probe the antisymmetric interband geometry, with the latter two
    carrying additional energy weighting.
    (d) Regular longitudinal optical conductivity at the
    field-dependent probe energy \(\hbar\omega=4.5\Delta_\Gamma(h_0)\),
    obtained from the symmetric quantum-metric sector.
    Here \(\Delta_\Gamma=E_6(\Gamma)-E_5(\Gamma)\).
    The correlated evolution of panels (a)--(d)
    reflects their common origin in the quantum geometry
    reconstructed by \(h_0\).
    All curves are computed at fixed filling $n=0.95$.
    }

    \label{fig:4}

\end{figure*}

\subsection{Response functions from geometry tensor}

The response functions considered below are governed by the same interband
geometric tensor. Its antisymmetric part provides the Berry-curvature weights
entering the anomalous Hall conductivity, orbital magnetization, and integrated magnetic
circular dichroism (MCD), whereas its symmetric part provides the
quantum-metric weight entering the regular longitudinal optical conductivity.
This common geometric structure allows these responses to be treated within a
unified framework of quantum geometric tensor (QGT).

The quantum geometric tensor characterizes how the Bloch eigenstates vary
across momentum space. Its real part, the quantum metric, measures the
infinitesimal distance between neighboring Bloch states, while its imaginary
part gives the Berry curvature and encodes their local geometric phase
structure.

For a pair of Bloch bands \(n\) and \(m\), the interband geometric
tensor is
\begin{equation}
\chi^{mn}_{\mu\nu}(\mathbf k)
=
\langle u_{n\mathbf k}|\, i\partial_{k_\mu} u_{m\mathbf k}\rangle
\langle u_{m\mathbf k}|\, i\partial_{k_\nu} u_{n\mathbf k}\rangle .
\label{eq:interband_geometric_tensor}
\end{equation}
Its real and imaginary parts define the interband-resolved quantum metric
and Berry curvature density,
\begin{equation}
g^{mn}_{\mu\nu}
=
\mathrm{Re}\,\chi^{mn}_{\mu\nu},
\quad
\Omega^{mn}_{\mu\nu}
=
-2\,\mathrm{Im}\,\chi^{mn}_{\mu\nu}.
\label{eq:berry_curvature_density}
\end{equation}
The conventional quantum geometric tensor of band \(n\)
~\cite{provost_riemannian_1980,kolodrubetz_geometry_2017}
is obtained by summing these contributions over all other bands,
\begin{equation}
\mathcal Q^{n}_{\mu\nu}(\mathbf k)
=
\sum_{m\neq n}\chi^{mn}_{\mu\nu}(\mathbf k)
=
g^{n}_{\mu\nu}(\mathbf k)
-\frac{i}{2}\Omega^{n}_{\mu\nu}(\mathbf k),
\label{eq:ordinary_qgt}
\end{equation}
with
\begin{equation}
g^{n}_{\mu\nu}
=
\sum_{m\neq n}g^{mn}_{\mu\nu},
\quad
\Omega^{n}_{\mu\nu}
=
\sum_{m\neq n}\Omega^{mn}_{\mu\nu}.
\label{eq:band_quantum_geometry}
\end{equation}

Throughout the response discussion, \(e>0\) denotes the magnitude of
the electronic charge (the electron charge is \(-e\)), and the
Hall convention is \(\sigma_{xy}=j_x/E_y\).  We use angular frequency
\(\omega\), so a transition of energy \(\Delta_{mn}=E_m-E_n\)
has \(\omega_{mn}=\Delta_{mn}/\hbar\).

The conventional band QGT sums the pair-resolved geometric contributions over
all other bands and therefore does not retain the energy and occupation of each
individual interband transition. Dynamical response, by contrast, resolves
these channels through their occupations and transition energies. We therefore
organize the response functions using the time-dependent quantum geometric
tensor (tQGT)~\cite{verma_instantaneous_2025,verma_quantum_2025}.  In the
zero-temperature limit it is the occupied--unoccupied projected dipole
correlator,
\begin{align}
Q_{\mu\nu}(t)
&=
\int_{\mathrm{BZ}}\frac{d^2k}{(2\pi)^2}\,
\operatorname{Tr}\!\left[P r_\mu(0)\, Q r_\nu(t)\right]_{\mathbf{k}}
\label{eq:Q28}
\\
&=
\int_{\mathrm{BZ}}\frac{d^2k}{(2\pi)^2}
\sum_{n\neq m}
f_{n\mathbf{k}}\bigl(1-f_{m\mathbf{k}}\bigr)\,
e^{i\omega_{mn}(\mathbf{k})t}
\nonumber\\
&\quad\times
\left[
g_{\mu\nu}^{mn}(\mathbf{k})
-\frac{i}{2}\Omega_{\mu\nu}^{mn}(\mathbf{k})
\right].
\label{eq:Q29}
\end{align}
Here \(\mu,\nu\) denote spatial directions and \(m,n\) label Bloch bands.
The occupation factor is \(f_{n\mathbf{k}}=f(E_{n\mathbf{k}})\), with the
chemical potential fixed by the filling.  The displayed trace with
projectors refers to zero temperature; its band-sum extension at finite
temperature uses the factors \(f_n(1-f_m)\), without identifying fractional
occupations with idempotent projectors.  The zero-temperature projectors are
\begin{equation}
P(\mathbf k)=
\sum_{n\in\mathrm{occ}}
|u_{n\mathbf k}\rangle
\langle u_{n\mathbf k}|,
\quad
Q(\mathbf k)=1-P(\mathbf k),
\end{equation}
and the interband transition energy is
\begin{equation}
\omega_{mn}(\mathbf k)
=
\frac{E_{m\mathbf k}-E_{n\mathbf k}}{\hbar},
\quad
\Delta_{mn}=\hbar\omega_{mn}.
\end{equation}

Equation~\eqref{eq:Q29} retains the same geometric weights
\(\chi^{mn}_{\mu\nu}\) as the conventional QGT, while resolving them
by occupation and transition energy.  The retarded current--current Kubo
formula gives the conductivity.  Its absorptive, Hermitian part is defined
by \(\sigma^{\mathrm{abs}}_{\mu\nu}
=(\sigma_{\mu\nu}+\sigma_{\nu\mu}^{*})/2\).
For positive frequency the interband contribution is
\begin{align}
\sigma^{\mathrm{abs}}_{\mu\nu}(\omega)
={}&\frac{\pi e^2}{\hbar}
\int_{\mathrm{BZ}}\frac{d^2k}{(2\pi)^2}
\sum_{E_{m\mathbf k}>E_{n\mathbf k}}
\left(f_{n\mathbf k}-f_{m\mathbf k}\right)
\notag\\
&\times\Delta_{mn}\,
\chi_{\mu\nu}^{mn}(\mathbf k)\,
\delta\!\left(\hbar\omega-\Delta_{mn}\right).
\label{eq:conductivity}
\end{align}
This Kubo spectral form makes the occupation difference explicit and
distinguishes the dissipative optical response from the reactive response.
It also fixes the optical sign convention consistently with
Eq.~\eqref{eq:berry_curvature_density}.  The reactive part follows from
causality and Kramers--Kronig relations.

\subsubsection{Berry curvature and anomalous Hall conductivity}

The DC antisymmetric response gives the intrinsic anomalous Hall conductivity~\cite{nagaosa_anomalous_2010}.  With the convention
\(\sigma_{xy}=j_x/E_y\) and
\(\Omega_{xy}^{n}=-2\,\mathrm{Im}\,\mathcal Q_{xy}^{n}\),
the intrinsic contribution is
\begin{equation}
\mathrm{Re}\,\sigma_{xy}(0)
=
-\frac{e^2}{\hbar}
\int_{\mathrm{BZ}}\frac{d^2k}{(2\pi)^2}
\sum_{n}
f_{n\mathbf k}\,
\Omega^{n}_{xy}(\mathbf k).
\label{eq:hall_conductivity}
\end{equation}
Thus \(\sigma_{xy}\) is the occupied Berry-curvature integral, with
its overall sign fixed by the current and curvature conventions.
\begin{figure*}[t]
    \centering

    \begin{minipage}[c]{0.68\textwidth}
        \centering
        \includegraphics[width=\linewidth]{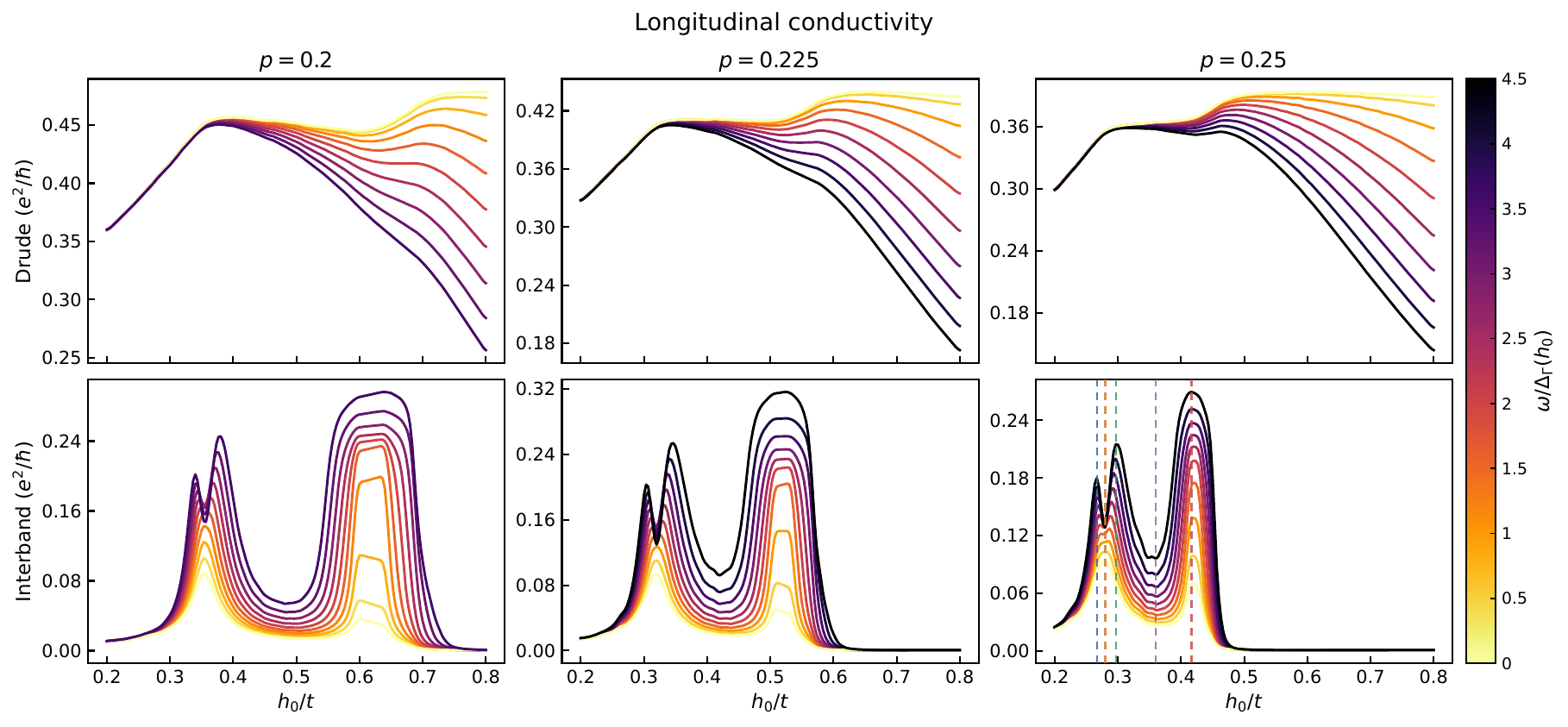}
    \end{minipage}
    \hfill
    \begin{minipage}[c]{0.30\textwidth}
        \centering
        \includegraphics[width=\linewidth]{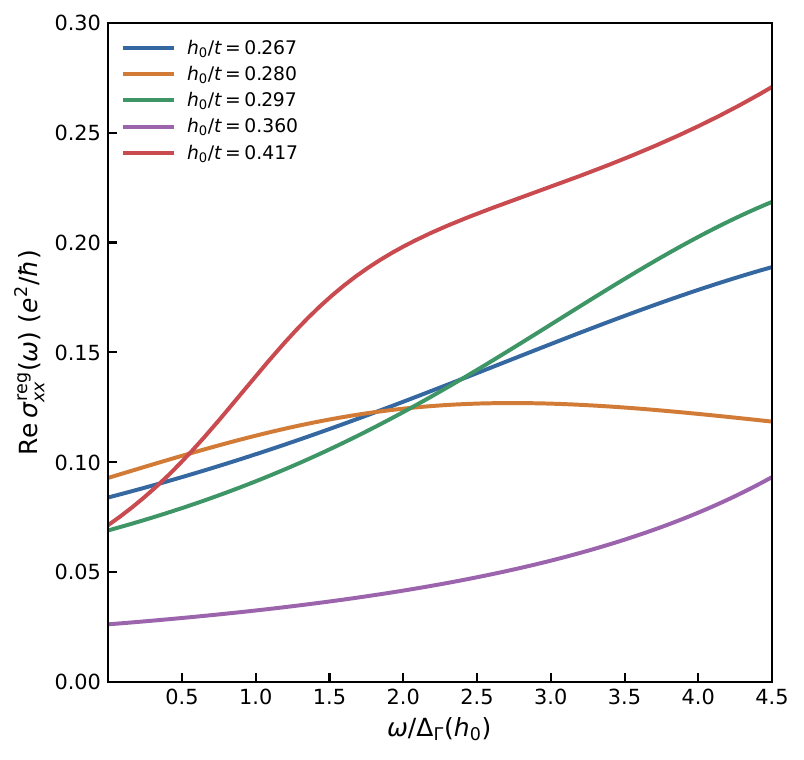}
    \end{minipage}

    \caption{
    Longitudinal optical conductivity at fixed filling $n=0.95$.
    \textbf{Left:} Intraband (Drude, upper row) and regular interband
    (lower row) contributions as functions of the time-reversal-breaking
    hopping $h_0/t$, for $p=0.20$, $0.225$, and $0.25$.
    The colors indicate the normalized probe energy
    $\hbar\omega/\Delta_\Gamma(h_0)$, where
    $\Delta_\Gamma(h_0)=E_6(\Gamma)-E_5(\Gamma)$
    is the direct gap between the two highest bands at $\Gamma$, which is cubic order in $h_0$.
    Each colored curve corresponds to a fixed ratio
    $\hbar\omega/\Delta_\Gamma(h_0)$, so the physical probe frequency
    varies with $h_0$.  In the plots, the frequency-axis label
    $\omega/\Delta_\Gamma$ uses the numerical convention $\hbar=1$,
    with the plotted $\omega$ representing photon energy.
    \textbf{Right:} Frequency dependence of the regular interband
    conductivity for $p=0.25$ at five selected values of $h_0/t$.
    The horizontal axis uses the same normalized photon energy
    $\hbar\omega/\Delta_\Gamma(h_0)$, with $h_0$ held fixed along each curve.
    The colored vertical dashed lines in the lower-right panel
    of the left figure mark these five values of $h_0/t$,
    with colors matching the spectra on the right.
    }
    \label{fig:AC-frequency}
\end{figure*}
\subsubsection{Orbital magnetization and magnetic circular dichroism}
Orbital magnetization and MCD are distinct energy-weighted geometric
responses.  Orbital magnetization is an equilibrium quantity, whereas MCD
is obtained from the absorptive optical conductivity.  Both involve the
antisymmetric interband geometric matrix elements, but with different
occupation and energy weights.  At zero temperature, using the modern
theory of orbital magnetization
~\cite{thonhauser_orbital_2005,ceresoli_orbital_2006,thonhauser_theory_2011,xiao_berry_2005,shi_quantum_2007,resta_magnetic_2020,yin_large_2024},
the out-of-plane magnetization density is
\begin{align}
M_z
=&
\frac{e}{\hbar}
\sum_n
\int_{\mathrm{BZ}} \frac{d^2k}{(2\pi)^2}
\nonumber\\
&\times
\mathrm{Im}
\Big\langle
\partial_{k_x} u_{n\mathbf k}
\Big|
H_{\mathbf k}+E_{n\mathbf k}-2\mu
\Big|
\partial_{k_y} u_{n\mathbf k}
\Big\rangle
f_{n\mathbf k}
\label{eq:orbmag_modern}
\end{align}
Inserting a complete set of Bloch states and using
\(\Omega_{xy}^{mn}=-2\,\mathrm{Im}\,\chi_{xy}^{mn}\),
the same expression becomes the Berry-curvature energy moment
\begin{align}
M_z
=
&-\frac{e}{2\hbar}
\sum_n
\int_{\mathrm{BZ}}\frac{d^2k}{(2\pi)^2}\notag \\
&\times\sum_{m\neq n}
\left[
\Delta_{mn}+2(E_{n\mathbf k}-\mu)
\right]
\Omega^{mn}_{xy}(\mathbf k)
f_{n\mathbf k}.
\label{eq:orbmag_berry_moment}
\end{align}
Here \(M_z\) is the physical orbital magnetization per unit area;
its relation to a magnetic moment per unit cell introduces the unit-cell
area.  The finite-temperature thermodynamic extension requires additional
Fermi--Dirac terms and is not obtained solely by replacing the
zero-temperature occupation by a smooth Fermi function.

For circular polarization vectors
\(\mathbf e_{\pm}=(\hat{\mathbf x}\pm i\hat{\mathbf y})/\sqrt2\),
define \(\sigma_{\mathrm{abs}}^{\pm}
=\mathbf e_\pm^\dagger\sigma^{\mathrm{abs}}\mathbf e_\pm\).
The magnetic circular dichroism (MCD) spectral weight is the
difference of these absorptive conductivities
~\cite{souza_dichroic_2008},
\begin{equation}
\sigma^{-}_{\mathrm{abs}}-\sigma^{+}_{\mathrm{abs}}
=
2\,\mathrm{Im}\,\sigma^{\mathrm{abs}}_{xy}(\omega),
\label{eq:mcd_definition}
\end{equation}
with the sign fixed by the explicit definitions of \(\mathbf e_\pm\).
Integrating over photon energy \(\hbar\omega>0\) gives
\begin{align}
&\mathrm{MCD}
\equiv\int_0^\infty d(\hbar\omega)\,
\bigl[\sigma_{\mathrm{abs}}^-(\omega)
-\sigma_{\mathrm{abs}}^+(\omega)\bigr]\notag\\
&=-\frac{\pi e^2}{\hbar}
\int_{\mathrm{BZ}}\frac{d^2k}{(2\pi)^2}
\sum_{E_{m\mathbf k}>E_{n\mathbf k}}
\left(f_{n\mathbf k}-f_{m\mathbf k}\right)
\Delta_{mn}\,\Omega^{mn}_{xy}(\mathbf k),
\label{eq:mcd_formula}
\end{align}

Thus orbital magnetization and integrated MCD involve the same
interband Berry-curvature matrix elements as the Hall response, but with
different energy and occupation weights.  In particular, they are not
identical observables even when both are nonzero in a time-reversal-broken
state.

\subsubsection{Longitudinal AC conductivity}

The longitudinal optical conductivity separates into an intraband Drude part
and a regular interband part,
\begin{equation}
\mathrm{Re}\,\sigma_{xx}(\omega)
=
\pi\left[
D\delta(\omega)+\Pi_{xx}(\omega)
\right].
\label{eq:sigma_xx_decomp}
\end{equation}
The Drude weight is
\begin{equation}
D
=
e^2
\int_{\mathrm{BZ}}\frac{d^2k}{(2\pi)^2}
\sum_n
\left(-\partial_\epsilon f\right)_{\epsilon=\epsilon_{n\mathbf k}}
\left[v_{n,x}(\mathbf k)\right]^2,
\label{eq:drude_weight}
\end{equation}
where \(v_{n,x}=\hbar^{-1}\partial_{k_x}E_{n\mathbf k}\), which
captures intraband dynamics.  The regular contribution is $\Pi_{xx}(\omega)
=$
\begin{align}
\frac{e^2}{\hbar}
\int_{\mathrm{BZ}}\frac{d^2k}{(2\pi)^2}
\sum_{E_{m\mathbf k}>E_{n\mathbf k}}
f_{nm}\,
\Delta_{mn}\,
g^{nm}_{xx}(\mathbf k)\,
\delta(\hbar\omega-\Delta_{mn}),
\label{eq:regular_ac}
\end{align}
where \(f_{nm}=f_{n\mathbf k}-f_{m\mathbf k}\). The delta function selects interband transitions satisfying $\hbar\omega=E_{m\mathbf{k}}-E_{n\mathbf{k}}$, while the occupation factors impose Pauli blocking and the interband quantum metric $g_{xx}^{nm}(\mathbf{k})$ determines the geometric weight of each transition, allowing the optical response to develop pronounced features when resonant transitions probe the quantum-geometric pinch points.

Figure~\ref{fig:AC-frequency} shows the corresponding frequency-resolved
longitudinal response. The intraband contribution evolves smoothly with
\(h_0\), whereas the regular interband contribution develops pronounced
frequency-dependent peaks. As expected from Eq.~\eqref{eq:regular_ac}, these
features arise when the probe frequency becomes resonant with the
field-dependent interband splittings, with their strength weighted by the
interband quantum metric.
The \(h_0\)-dependent optical curves at fixed
\(\hbar\omega/\Delta_\Gamma(h_0)\) follow a \emph{moving} photon-energy
window; they should not be interpreted as field sweeps at one fixed
laboratory frequency.

\subsection{Response functions as a function of $h_0$ arising from quantum-geometric pinching}

As established in Sec.~\ref{sec:band_symmetry}, the TR-breaking reconstruction
produces quantum geometry pinch points near the central
and satellite massive-Dirac regions, with
\(\delta q_{QG}/q^\ast \rightarrow 0\) in the weak-\(h_0\) limit.
We now examine how these pinch points enter the finite-filling
response functions.

We use \(t_0=t_1\equiv t=1\), \(h_1=0\), \(s=-1\), and filling \(n=0.95\),
while varying the Slater--Koster parameter \(p\) to test the dependence on
orbital hopping parameters.
Figure~\ref{fig:3} shows the evolution of the Berry curvature and quantum metric. Figure~\ref{fig:4} shows the response functions as a function of \(h_0/t\).

Two effects evolve simultaneously with \(h_0\).
First, the reconstructed central and three symmetry-related satellite Dirac
regions carry strongly concentrated Berry curvature, with positions and
widths that evolve with \(h_0/t\).
Second, the same TR-breaking hopping modifies the Fermi surface.
At fixed filling, the response functions are determined by
occupation-weighted momentum-space integrals of the interband geometry.
Their evolution therefore depends on the relative motion of the Fermi contour
and the concentrated geometric weight.
Because the Hall, orbital-magnetic, dichroic, and regular optical
responses are all generated by the same reconstructed geometry tensor,
their pronounced features occur over related ranges of \(h_0/t\).

For the filling shown in Fig.~\ref{fig:3}, the dominant evolution occurs as
the Fermi surface samples the central region near \(\Gamma\) and the three
satellite regions along the symmetry-related \(\Gamma\)--\(M'\) directions.
The resulting extrema and sign reversals reflect changes in the
occupation-weighted geometric contributions and do not require a global gap
closing or large accumulation of density of states.
The qualitative response structure persists under moderate changes in
filling, although the magnitudes and characteristic values of \(h_0/t\)
shift as the chemical potential changes. Here $h_0$ is treated as an effective tuning parameter rather than a direct microscopic measure of the applied field.

\begin{figure}[t]
    \centering
    \includegraphics[width=0.48\columnwidth]
    {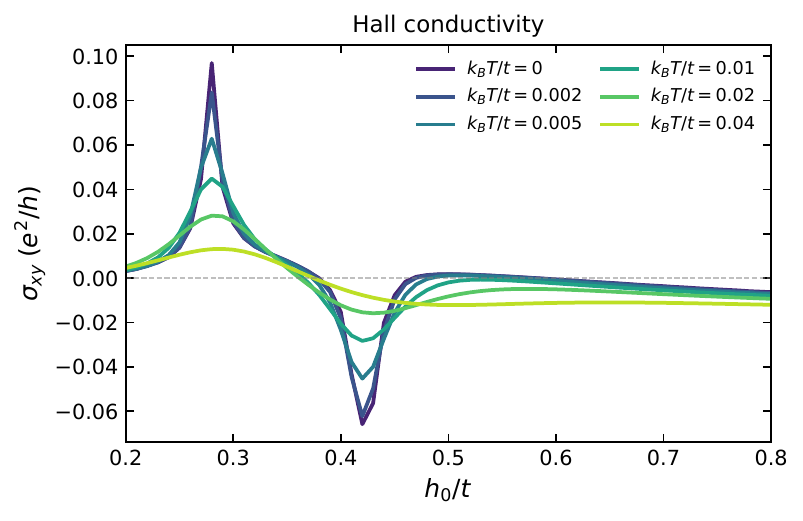}
    \hfill
    \includegraphics[width=0.48\columnwidth]
    {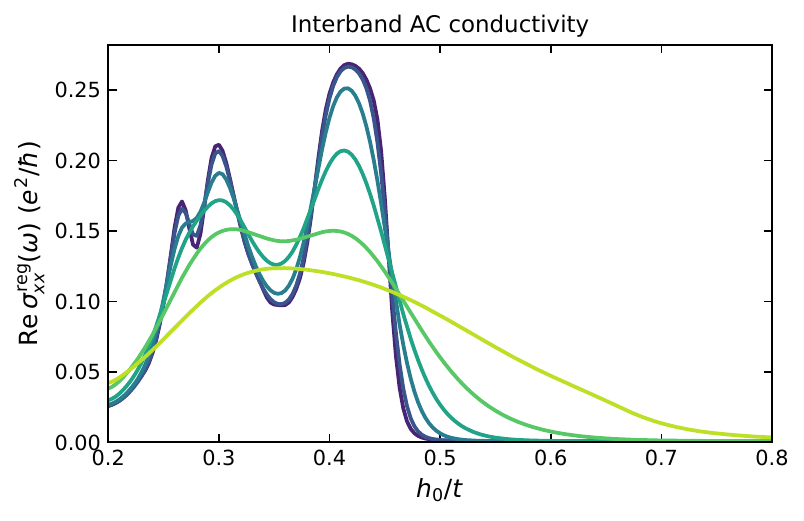}

    \caption{
    Finite-temperature intrinsic anomalous Hall conductivity
    (left) and regular interband optical conductivity (right)
    at $p=0.25$ and filling $n=0.95$.
    The colors indicate $k_{\mathrm B}T/t$, as labeled in the
    left panel.
    The optical response is evaluated at the probe frequency
    $\hbar\omega=4.5\Delta_\Gamma(h_0)$, where
    $\Delta_\Gamma(h_0)=E_6(\Gamma)-E_5(\Gamma)\propto h_0^3$
    is the splitting between the two highest bands at $\Gamma$.
    The chemical potential is adjusted to maintain fixed filling.
    }
    \label{fig:finite_T}
\end{figure}

\subsection{Robustness of the sharp responses at finite temperatures}
\label{sec:finite_T}

In the material realization of the minimal lattice model, a main role of temperature is to control the effective magnetization-induced imaginary-hopping parameter $h_0$, by modifying the magnitude of the Mn ordered moments.
Beyond this main role, here we discuss additional modifications to the results above by finite temperature.

The intrinsic Hall
conductivity can be expressed as a thermal convolution of
its zero-temperature response,
\begin{equation}
\sigma_{xy}(T,\mu,h_0)
=
\int_{-\infty}^{\infty}d\varepsilon\,
\left[-\frac{\partial f_T(\varepsilon-\mu)}
{\partial\varepsilon}\right]
\sigma_{xy}(0,\varepsilon,h_0),
\label{eq:hall_finiteT_convolution}
\end{equation}
where
\(f_T(x)=[1+e^{x/(k_{\mathrm B}T)}]^{-1}\).
An analogous convolution holds for the regular interband
optical conductivity at fixed photon energy.
In our calculations, the chemical potential is adjusted
with temperature and $h_0$ to maintain the fixed filling
$n=0.95$.

Thermal broadening smooths the occupation-weighted
quantum-geometric responses, progressively suppressing
their sharp features without modifying the underlying
momentum-space geometry.
As shown in Fig.~\ref{fig:finite_T}, the pronounced
extrema in both the intrinsic Hall and regular optical
conductivities remain visible at finite temperatures,
although their amplitudes decrease as temperature
increases. The optical response is evaluated at
$\hbar\omega=4.5\Delta_\Gamma(h_0)$.

\section{Relation to bilayer and rhombohedral multilayer graphene}
\label{sec:rhombohedral graphene}
In rhombohedral $N$-layer (or bilayer) graphene, the minimal low-energy
Hamiltonian hosts a band touching with $q^N$ dispersion
and winding number $N$, up to the overall valley sign ~\cite{koshino_trigonal_2009}.
Additional interlayer hoppings introduce trigonal warping
and reconstruct the higher-order band touching into
multiple Dirac points, whose arrangement is constrained
by $C_3$ rotational symmetry.
For typical hopping parameters, the reconstruction
yields $3\lfloor (N+1)/3\rfloor$ satellite Dirac points,
each with winding $+1$, together with a possible central Dirac
point of winding $+1$ or $-1$ for $N\equiv 1$ or
$-1\pmod{3}$, respectively; no central Dirac point
appears for $N\equiv 0\pmod{3}$. The total winding
$N$ is thus preserved~\cite{koshino_trigonal_2009}.
For example, bilayer graphene ($N=2$) exhibits the
same $1+3$ reconstruction as our model, while trilayer rhombohedral
graphene ($N=3$) exhibits three satellite Dirac points
without a central one
~\cite{degail_magnetic_2012,zhang_band_2010,feng_quantum_2026}.

As we now argue, quantum
geometry pinch points can in principle also arise in these systems.
We denote the nearest-neighbor intralayer hopping by
$\gamma_0$, the vertical interlayer hopping by $\gamma_1$,
and the skew interlayer hopping by $\gamma_3$.
While $\gamma_0$ and $\gamma_1$ determine the quadratic
dispersion of the parent band touching, $\gamma_3$
introduces trigonal warping and reconstructs it into
satellite Dirac cones as described above. A Dirac mass $m$ can be generated
independently in various ways, including by time-reversal-breaking such as magnetization or valley polarization or by an interlayer potential difference
induced by a (small) perpendicular electric displacement
field~\cite{koshino_trigonal_2009}.

The reconstruction satellite-cone momentum and characteristic Dirac
velocity scale as $q^\ast\sim\gamma_1|v_3|/(\hbar v^2)$
and $v_D\sim|v_3|$, respectively, where $v\propto\gamma_0$
and $v_3\propto\gamma_3$ are the velocity parameters
associated with the corresponding hoppings.
The relative width of the quantum-geometric structures
therefore scales as
\begin{equation}
    \frac{\delta q_{\rm QG}}{q^\ast}
    \sim \frac{|m|}{\hbar v_D q^\ast}
    \sim \frac{|m|}
    {\gamma_1(\gamma_3/\gamma_0)^2}.
\end{equation}
Quantum geometry pinch points can thus arise when
$|m|\ll\gamma_1(\gamma_3/\gamma_0)^2$.
Since the reconstruction and mass are controlled by
distinct microscopic parameters, the pinch points may be more controllable, though identifying their manifestation in linear responses would require a separate analysis.

\section{Outlook}

The central result of this work is a hierarchy between the reconstruction
and gap scales generated by the same nonuniform time-reversal-breaking
perturbation. The QBT is reconstructed at \(q^\ast\sim h_0\) into one central
and three symmetry-related Dirac regions, while the mass of the upper chiral
doublet appears only at \(m\sim h_0^3\). Since the corresponding Dirac
velocity scales as \(v_D\sim h_0\), the characteristic momentum width of the
Berry-curvature and quantum-metric structures becomes parametrically smaller
than the separation between the reconstructed regions,
\(\delta q_{\rm QG}/q^\ast\sim h_0\rightarrow0\). The resulting quantum
geometry pinch points therefore occur in QGT and produce pronounced structure across response functions considered here, without requiring a global gap closing or a pronounced accumulation of density of states.

The reconstruction and gap scales have distinct scales despite related microscopic origins.
The nonuniform chirality pattern generates the momentum-dependent
reconstruction of the QBT already at linear order in \(h_0\). By contrast,
although time-reversal covariance requires the mass to be odd in \(h_0\), it
does not forbid a linear mass. The linear contribution vanishes
because the TR-breaking perturbation has zero first-order projection onto the
upper QBT doublet as a consequence of its internal wavefunction structure
and the directed imaginary-hopping pattern. We refer to this as a wavefunction-induced first-order cancellation. Together with
time-reversal covariance, this cancellation delays the leading mass to cubic
order and produces the scaling hierarchy underlying the geometric pinching.

The cubic scaling is specific to the present realization, but the distinction
between reconstruction of a low-energy wavefunction texture and its
subsequent mass regularization is more general. Higher-winding band touchings
are known to act as parent nodes that can resolve into multiple lower-winding
Dirac points under trigonal warping, interactions, optical driving, or other
symmetry-lowering perturbations
~\cite{degail_magnetic_2012,ray_quantum_2018,du_quadratic_2017}. Because the quantum
geometric tensor measures the momentum-space variation of the Bloch wave
functions~\cite{hwang_wavefunction_2021,jung_quantum_2024}, resolving a
higher-winding touching also redistributes its quantum geometry among the
split nodes. When the characteristic geometric width $|m|/v_D$ decreases parametrically faster than the separation
$q_*$ between reconstructed Dirac regions, the
quantum-geometric features become increasingly
localized in momentum space.

The 3-site triangular-lattice chirality pattern is quite general and also has a
material motivation in Mn$_3$Si$_2$Te$_6$. The inequivalent Mn environments above and below the
Te plane provide a spatially nonuniform time-reversal-breaking orbital
environment for the Te-derived states, represented phenomenologically in our
model by the bond-dependent imaginary hopping \(h_0\). An applied magnetic
field can modify this orbital environment through changes in the Mn magnetic
configuration and associated orbital-current pattern. Accordingly, \(h_0\)
should be viewed as an effective tuning coordinate rather than as a
microscopic measure of the external field. A strongly nonmonotonic and
current-sensitive Hall response has already been observed experimentally in
Mn$_3$Si$_2$Te$_6$~\cite{zhang_currentsensitive_2024}.
The strong angle dependence of its observed colossal magnetoresistance can also be related to the $h_0$ nonmonotonicity, keeping in mind that $h_0$ captures only the $c$-axis component of the magnetization and hence only the $c$-axis component of an applied external magnetic field.
Although our minimal model is not
intended to reproduce this field dependence quantitatively, it provides a band-geometric mechanism by which a field-tunable chirality pattern can generate pronounced nonmonotonic response. More broadly, concentrating quantum geometry into narrow momentum-space regions makes geometric
responses especially sensitive to changes in occupation,
transition energies, and the tuning of the reconstructed
bands. This sensitivity is reflected not only in
the Hall response but also in orbital magnetization,
integrated MCD, and the regular longitudinal optical
conductivity, which probe complementary sectors and
weightings of quantum geometry.

Since the mechanism we identify for eliminating the $h_0$-linear mass term relies only on the $k=0$ wavefunction structure and general symmetry constraints, it is generic and is likely to also arise in other systems. In addition, as discussed in Sec.~\ref{sec:rhombohedral graphene} for rhombohedral graphene,
the hierarchy $|m|\ll\hbar v_D q^\ast$ underlying
quantum geometry pinch points can also arise in systems with different
microscopic mechanisms controlling the reconstruction
and mass scales. Identifying other realizations of
this hierarchy is a direction for future work.

Beyond the linear responses studied here, quantum
geometry pinch point features also modify nonlinear
transport and optical responses
~\cite{mercaldo_orbital_2023,das_intrinsic_2023,
ahn_lowfrequency_2020,ahn_riemannian_2022,
ghosh_probing_2024,sodemann_quantum_2015,
ma_observation_2019}.
Indeed the behavior as a function of finite $h_0$ observed here could be viewed as a nonlinear response, with $h_0$ being the finite strength Mn spin magnetization which is nonlinearly influenced by external fields. Additional combinations of linear and beyond-linear responses remain to be explored.
We also note that similar multiorbital triangular-lattice structures as considered here can also support intrinsic
orbital Hall transport~\cite{go_intrinsic_2018,phong_optically_2019,barbosa_orbital_2024}.

Another open theoretical direction concerns the effects of defects,
which are absent from our study of the clean periodic model.
Impurities are known to have the capacity to strongly modify or reverse electronic chirality
and generate new topological phases
~\cite{neehus_genuine_2025,xu_chirality_2026,
pachhal_topological_2026,seth_topological_2026}.
Recent calculations have also shown that dilute defects
can generate localized orbital-magnetization responses
and even reverse the net electric-field-induced
magnetization~\cite{pinho_defect_2026}.
In Mn$_3$Si$_2$Te$_6$, defects may alter the local
Mn--Te hybridization and bond-dependent
time-reversal-breaking hopping, and may be especially
consequential for the resistivity and its colossal
magnetoresistance, motivating further investigation
of their effects on orbital magnetization and transport.

\section{Acknowledgments}
We thank Gang Cao, Zhu-Xi Luo and Xueda Wen for helpful discussions.
This work was supported by the U.S. Department of Energy, Office of Science, Basic Energy Sciences, under Early Career Award Number DE-SC0025478.

\bibliography{references}
\appendix

\addcontentsline{toc}{section}{Appendix}
\renewcommand{\addcontentsline}[3]{}

\section{Band structure along the full high-symmetry path}
\label{appendix:full band structure}

\begin{figure*}[t]
    \centering

    \includegraphics[width=0.80\textwidth]
    {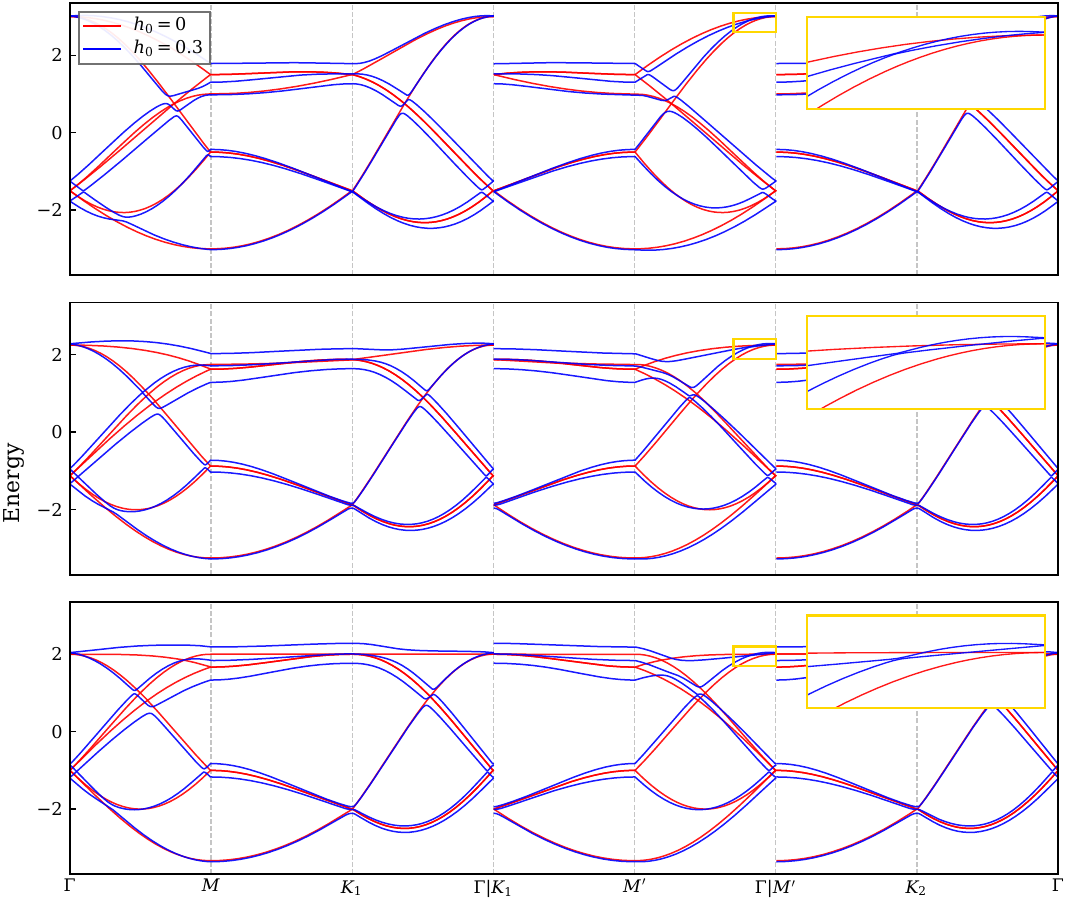}

    \vspace{-0.5ex}

    \caption{
    Band structure of the three-site triangular model along the full piecewise
    high-symmetry path
    \(\Gamma \rightarrow M \rightarrow K_1 \rightarrow \Gamma
    \,|\, K_1 \rightarrow M' \rightarrow \Gamma
    \,|\, M' \rightarrow K_2 \rightarrow \Gamma\)
    for representative values \(p=0\), \(1/4\), and \(1/3\).
    The remaining parameters are fixed at
    \(s=-1\), \(t_0=t_1=1\), and \(h_1=0\).
    Red and blue curves denote \(h_0=0\) and \(h_0=0.3\), respectively.
    The gold insets magnify the near-reclosing of the two upper bands along the
    \(M'\rightarrow\Gamma\) segment. At \(h_0=0.3\), the Chern numbers of the six bands, ordered by increasing energy, are \((-3,3,-3,5,-2,0)\), \((-1,3,-5,2,1,0)\), and \((-1,3,-2,-1,1,0)\) for \(p=0,\ 1/4,\) and \(1/3\), respectively.
    }

    \label{fig:app full band structure}
\end{figure*}

In this appendix, we present the band structure of the three-site triangular
model along the piecewise high-symmetry path
\[
\Gamma \rightarrow M \rightarrow K_1 \rightarrow \Gamma
\;|\;
K_1 \rightarrow M^\prime \rightarrow \Gamma
\;|\;
M^\prime \rightarrow K_2 \rightarrow \Gamma ,
\]
for representative values of the Slater--Koster parameter \(p\) at fixed
\(s=-1\).
Figure~\ref{fig:app full band structure} shows the corresponding dispersions
for the time-reversal-symmetric limit \(h_0=0\) and for finite
time-reversal-breaking hopping \(h_0=0.3\).

For all values of \(p\) considered, the two highest bands form a quadratic
band touching at \(\Gamma\) when \(h_0=0\).
Finite \(h_0\) reconstructs this QBT into one central and three
symmetry-related satellite massive-Dirac regions, with the satellites located
along the three equivalent \(\Gamma\)--\(M^\prime\) directions.
Changing \(p\) modifies the overall bandwidth and the dispersion away from
\(\Gamma\), but the qualitative reconstruction of the upper-band QBT is
preserved throughout the parameter range shown.

\section{Block-diagonalizing \(H(\Gamma)\)}
\label{appendix:block-diagnolizing H gamma}

At the \(\Gamma\) point, all Bloch phase factors are unity and the three-sublattice part of the Hamiltonian inherits the \(C_3^{\bigtriangleup}\) symmetry of the triangular cluster. As a result, the \(\Gamma\)-point Hamiltonian can be organized by the eigenvalues of the threefold rotation acting on the sublattice sector, or equivalently by the lattice angular momentum \(\ell=0,\pm1\). This block structure follows from $C_3^\bigtriangleup$ symmetry rather than a particular choice of hopping parameters. In this appendix, we set
\(t_0=t_1=1\), \(h_1=0\), leave \(h_0,s,p\) as symbolic variables. We start from the local rotating orbital basis introduced in
Sec.~\ref{sec:hamiltonian_band},
\begin{equation}
\big\{
|A:p_r\rangle, |A:p_t\rangle,
|B:p_r\rangle, |B:p_t\rangle,
|C:p_r\rangle, |C:p_t\rangle
\big\},\notag
\end{equation}
where \(A,B,C\) label the three sublattices in counterclockwise order. Let
\begin{equation}
\omega=e^{i2\pi/3}.
\end{equation}
The transformation to definite \(C_3^{\bigtriangleup}\) angular momentum is
the discrete Fourier transform on the sublattice index. Denoting
\(\alpha_0=A\), \(\alpha_1=B\), and \(\alpha_2=C\), we define, for each
local orbital \(p_\mu\in\{p_r,p_t\}\),
\begin{equation}
|p_\mu,\ell\rangle
=
\frac{1}{\sqrt{3}}
\sum_{n=0}^{2}
\omega^{\ell n}
|\alpha_n:p_\mu\rangle,
\quad
\ell=0,+1,-1 .
\label{eq:ORL_basis_compact}
\end{equation}
With the convention that \(C_3^{\bigtriangleup}\) cyclically sends
\(A\to B\to C\to A\), these states transform as
\begin{equation}
\hat C_3^{\bigtriangleup}|p_\mu,\ell\rangle
=
\omega^{-\ell}|p_\mu,\ell\rangle .
\label{eq:ORL_C3_eigenvalue_appendix}
\end{equation}
We identify the three sectors as
\begin{equation}
O:\ell=0,\quad R:\ell=-1,\quad L:\ell=+1 .
\end{equation}
Thus \(R\) corresponds to the sublattice phase pattern
\((1,\omega^2,\omega)\), while \(L\) corresponds to
\((1,\omega,\omega^2)\).

We then reorder the transformed basis as
\begin{equation}
\big\{
|p_r,O\rangle, |p_t,O\rangle;\;
|p_r,R\rangle, |p_t,R\rangle;\;
|p_r,L\rangle, |p_t,L\rangle
\big\}.\notag
\end{equation}

In the \(C_3^{\triangle}\) angular-momentum basis, the \(\Gamma\)-point Hamiltonian is block diagonal,
\begin{equation}
H(\Gamma)
=
\mathrm{diag}\!\left(H_{\ell=0},H_{\ell=-1},H_{\ell=+1}\right)
\equiv
\mathrm{diag}(H_O,H_R,H_L).
\label{eq:block H appendix}
\end{equation}
The block in angular-momentum sector \(\ell\) is
\begin{equation}
H_{\ell}
=
\omega^{\ell}T+\omega^{-\ell}T^\dagger,
\quad
\ell=0,+1,-1.
\label{eq:Hell_compact}
\end{equation}
Here \(T\) denotes the representative nearest-neighbor hopping block for the
positive cyclic bond direction in the local orbital basis, and \(T^\dagger\)
denotes the corresponding block for the reversed bond direction.

For the \(t\)-\(h_0\) model discussed in the main text, we write the
\(\Gamma\)-point blocks as
\begin{equation}
H_\ell = H_{\ell,t}+H_{\ell,h_0},
\quad
\ell=0,+1,-1,
\end{equation}
We also define
\begin{equation}
v^+ = s+p,
\quad
v^- = s-p .
\label{eq:vpm_definition_appendix}
\end{equation}

For the real-hopping reference part with \(t_0=t_1=1\), the three
nearest-neighbor bond directions obey
\(\sum_{j=1}^{3}\hat{\mathbf d}_j\hat{\mathbf d}_j^{\top}
=\frac32 I\), so that
\(\sum_j\mathcal T(\hat{\mathbf d}_j)=\frac32(s+p)I\).
Including the minus sign in the real bond amplitude \(-t\), and using
the local orbital convention in Eq.~\eqref{eq:SK_local}, we obtain
\begin{equation}
H_{0,t}
=
\frac{3v^+}{2}I,
\quad
H_{\ell,t}
=
-\frac{3v^+}{4}
\left(I+3\ell\,\sigma_y\right),
\quad
\ell=\pm1 .
\label{eq:H_t_blocks_appendix}
\end{equation}
The \(h_0\)-dependent inner-triangle perturbation gives
\begin{equation}
H_{0,h_0}
=
\frac{\sqrt{3}}{2}\,h_0v^+\,\sigma_y,
\label{eq:H0_h_appendix}
\end{equation}
and, for the \(R/L\) sectors,
\begin{equation}
H_{\ell,h_0}
=
\frac{\sqrt{3}h_0}{4}
\left[
v^+\left(\ell I-\sigma_y\right)
+
2\ell v^-\sigma_z
\right],
\quad
\ell=\pm1 .
\label{eq:Hell_h_appendix}
\end{equation}

At \(h_0=0\), these blocks give, in the regime \(v^+<0\) used in the main text,
\begin{equation}
\begin{aligned}
E_{O,+}=E_{O,-}=E_{R,-}&=E_{L,-}
=\frac{3v^+}{2},\\
E_{R,+}=E_{L,+}
&=-3v^+.
\end{aligned}
\label{eq:gamma_degeneracy_appendix}
\end{equation}
Thus the \(\Gamma\)-point spectrum contains one upper doublet and one lower
fourfold-degenerate manifold in the time-reversal-symmetric reference limit.

For positive \(h_0\) and \(v^+<0\), the exact \(O\)-sector levels are
\begin{equation}
E_{O,\pm}=\frac{3v^+}{2}\mp\frac{\sqrt3}{2}v^+h_0.
\end{equation}
The exact chiral-sector eigenvalues, with \(R:\ell=-1\) and
\(L:\ell=+1\), read
\begin{align}
E_{\ell,\pm}
={}&-\frac{3v^+}{4}+\frac{\sqrt3}{4}\ell v^+h_0\notag\\
&\pm\frac14\sqrt{(v^+)^2(9\ell+\sqrt3h_0)^2
+12(v^-)^2h_0^2}.
\label{eq:gamma_exact_chiral_appendix}
\end{align}

Expanding the exact block eigenvalues perturbatively for \(h_0\) up to the third order, we obtain the following leading terms for the full Hamiltonian \(H_t+H_{h_0}\). In the \(R\) sector,
\begin{equation}
\begin{cases}
E_{R,+}
\approx
-3v^+
-\dfrac{1}{6}\dfrac{(v^-)^2}{v^+}h_0^2
-\dfrac{1}{18\sqrt{3}}\dfrac{(v^-)^2}{v^+}h_0^3,
\\[10pt]
E_{R,-}
\approx
\left(
-\dfrac{\sqrt{3}}{2}h_0+\dfrac{3}{2}
\right)v^+
+\dfrac{1}{6}\dfrac{(v^-)^2}{v^+}h_0^2
+\dfrac{1}{18\sqrt{3}}\dfrac{(v^-)^2}{v^+}h_0^3.
\end{cases}
\label{eq:R_sector_expansion_appendix}
\end{equation}
In the \(L\) sector,
\begin{equation}
\begin{cases}
E_{L,+}
\approx
-3v^+
-\dfrac{1}{6}\dfrac{(v^-)^2}{v^+}h_0^2
+\dfrac{1}{18\sqrt{3}}\dfrac{(v^-)^2}{v^+}h_0^3,
\\[10pt]
E_{L,-}
\approx
\left(
\dfrac{\sqrt{3}}{2}h_0+\dfrac{3}{2}
\right)v^+
+\dfrac{1}{6}\dfrac{(v^-)^2}{v^+}h_0^2
-\dfrac{1}{18\sqrt{3}}\dfrac{(v^-)^2}{v^+}h_0^3.
\end{cases}
\label{eq:L_sector_expansion_appendix}
\end{equation}

These expansions give the hierarchy of \(\Gamma\)-point splittings quoted in the main text. The splitting between \(E_{R,-}\) and \(E_{L,-}\) is linear,
\begin{equation}
E_{R,-}-E_{L,-}
=
-\sqrt{3}\,h_0v^+
+
\mathcal O(h_0^3).
\label{eq:linear_gap}
\end{equation}
The splittings involving the \(O\) sector are quadratic at leading order,
\begin{equation}
E_{O,+}-E_{R,-}
\approx
E_{O,-}-E_{L,-}
\approx
-\frac{1}{6}\frac{(v^-)^2}{v^+}h_0^2.
\label{eq:quadratic_gap}
\end{equation}
The equality in Eq.~\eqref{eq:quadratic_gap} holds at the leading order shown; higher-order corrections need not be identical for the two splittings. Finally, the splitting of the upper chiral doublet is cubic,
\begin{equation}
E_{R,+}-E_{L,+}
=
-\frac{1}{9\sqrt{3}}
\frac{(v^-)^2}{v^+}
h_0^3
+
\mathcal O(h_0^5).
\label{eq:cubic_gap}
\end{equation}
With the low-energy basis ordered as \((R_+,L_+)\), the corresponding
\(\Gamma\)-point mass is
\begin{equation}
m_\Gamma=\frac{E_{R,+}-E_{L,+}}{2}
=-\frac{(v^-)^2}{18\sqrt3v^+}h_0^3+\mathcal O(h_0^5).
\label{eq:gamma_mass_corrected_appendix}
\end{equation}
For \(s=-1\) and \(p=0\), this gives
\(m_\Gamma=h_0^3/(18\sqrt3)+\mathcal O(h_0^5)\), in agreement
with the Brillouin--Wigner expansion in
Appendix~\ref{appendix:Brillouin Wigner perturbation}.

\begin{figure*}[t]
\centering

\begin{minipage}[c]{0.80\textwidth}
    \raggedright\textbf{(a)}\\[-0.3ex]
    \centering
    \includegraphics[width=\textwidth]{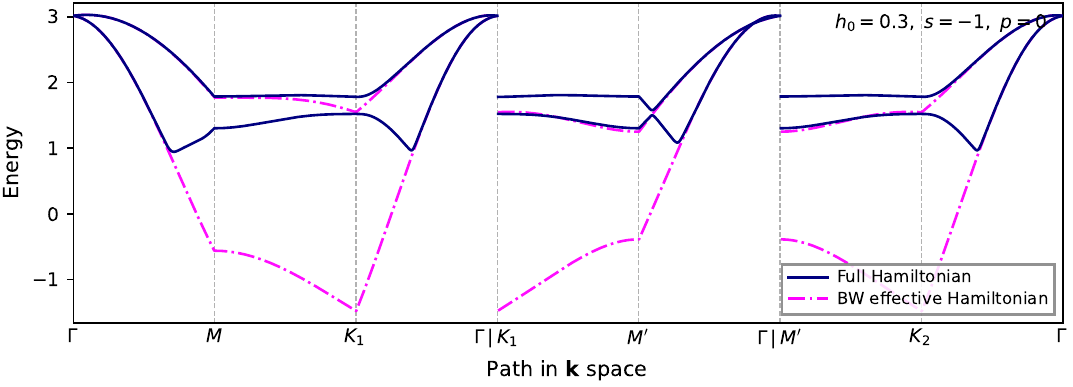}
\end{minipage}

\vspace{0.8ex}

\begin{minipage}[c]{0.80\textwidth}

    \noindent
    \begin{minipage}[t]{0.47\textwidth}
        \raggedright\textbf{(b)}
    \end{minipage}
    \hfill
    \begin{minipage}[t]{0.47\textwidth}
        \raggedright\textbf{(c)}
    \end{minipage}

    \vspace{-0.3ex}

    \centering
    \includegraphics[width=\textwidth]{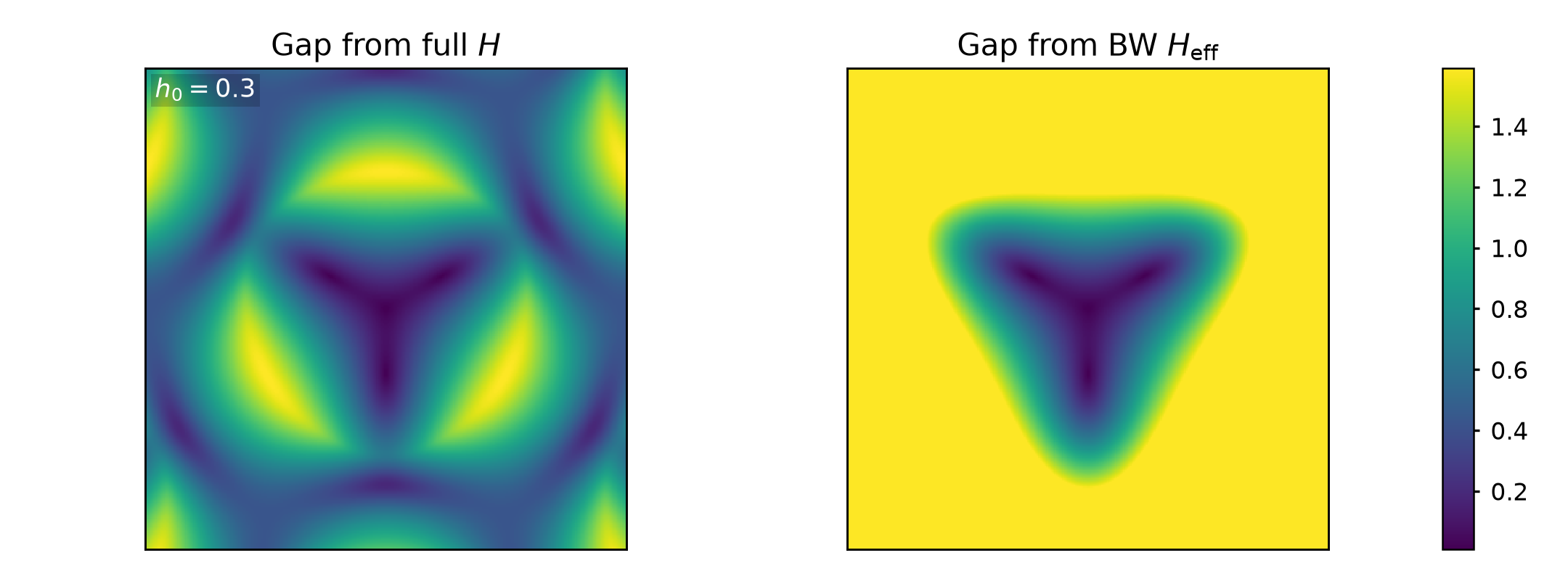}

\end{minipage}

\vspace{-0.5ex}

\caption{
Comparison between the full six-band model and the Brillouin--Wigner (BW)
low-energy theory near \(\Gamma\), for
\(t_0=t_1=1\), \(h_1=0\), \(s=-1\), \(p=0\), and \(h_0=0.3\).
\textbf{(a)} Band dispersions along the high-symmetry cuts used in the main
text.
Solid lines show the two highest eigenvalues of the full Bloch Hamiltonian
in Eq.~\eqref{eq:Hk_block}, while dash-dotted lines show the corresponding
eigenvalues of the frozen-projector BW Hamiltonian
\(H_{\mathrm{eff}}^{(\mathrm{lin})}\) defined in
Eq.~\eqref{eq:BW_Heff_lin}.
\textbf{(b)} Direct gap of the full model,
\(\Delta_{\mathrm{full}}(\mathbf{k})
=E^{\mathrm{full}}_6(\mathbf{k})-E^{\mathrm{full}}_5(\mathbf{k})\),
obtained from Eq.~\eqref{eq:Hk_block} in a momentum window around
\(\Gamma\).
\textbf{(c)} Direct gap of the BW theory,
\(\Delta_{\mathrm{BW}}(\mathbf{q})
=E^{\mathrm{BW}}_+(\mathbf{q})-E^{\mathrm{BW}}_-(\mathbf{q})\),
obtained from Eq.~\eqref{eq:BW_Heff_lin} over the same momentum window.
The BW theory reproduces the threefold arrangement of the off-\(\Gamma\)
low-gap minima and the low-energy dispersion near \(\Gamma\), while deviations
increase away from the expansion point.
}
\label{fig:BW_overview}

\end{figure*}

\section{Mass generation at the satellite Dirac cones}
\label{app:satellite_mass}

In this appendix, we show that the satellite Dirac cones
exhibit the same cubic mass scaling in $h_0$ as the
central Dirac cone in the uniform real-hopping model
with $t_0=t_1=1$ and $h_1=0$. We perform a joint
perturbative expansion in $\mathbf q$ and $h_0$
around the unperturbed Hamiltonian
\begin{equation}
    H_0=H_t(\Gamma),
\end{equation}
with the perturbation
\begin{equation}
    V(\mathbf q,h_0)
    =
    H_t(\mathbf q)-H_t(\Gamma)
    +H_{h_0}(\mathbf q).
    \label{eq:satellite_perturbation}
\end{equation}
The reference subspace is therefore spanned by
the same unperturbed $\Gamma$-point eigenstates
$|R_+^{(0)}\rangle$ and $|L_+^{(0)}\rangle$
used in Sec.~\ref{sec:band_symmetry}.
Although these states are generally not eigenstates
at finite momentum, we retain the fixed projector
$P$ onto their span and $Q=1-P$.
The BW effective Hamiltonian
in Eq.~\eqref{eq:BW_Heff_E} separates the
perturbative contributions into a direct projection
$PHP$ and virtual transitions through the
$Q$ subspace.
We examine their mass contributions separately.

First, we evaluate the direct projection in the
global Cartesian $(p_x,p_y)$ basis, following the
calculation in Sec.~\ref{sec:band_symmetry}.
We denote the Slater--Koster matrices along the
three positively oriented nearest-neighbor bond
directions by
\begin{equation}
    \mathcal T_j
    =
    pI+(s-p)\hat{\mathbf d}^{(j)}
    \hat{\mathbf d}^{(j)\top},
    \quad j=1,2,3.
\end{equation}
For a normalized orbital spinor $u$, consider
the reference state
\begin{equation}
    |\Psi_u\rangle
    =
    \frac{1}{\sqrt{3}}
    \begin{pmatrix}
        u\\u\\u
    \end{pmatrix}.
\end{equation}
The diagonal matrix element of the perturbation
in Eq.~\eqref{eq:satellite_perturbation} is
\begin{align}
    \langle\Psi_u|V|\Psi_u\rangle
    ={}&
    2\sum_{j=1}^{3}
    (1-\cos x_j)\,
    u^\dagger\mathcal T_j u
    \notag\\
    &-\frac{2h_0}{3}
    \sum_{j=1}^{3}
    \sin x_j\,
    u^\dagger\mathcal T_j u,
    \label{eq:satellite_direct_projection}
\end{align}
where $x_j=\mathbf q\cdot\mathbf d^{(j)}$.

For the circular orbital spinors $u_R$ and $u_L$
\begin{equation}
    u_R^\dagger\mathcal T_j u_R
    =
    u_L^\dagger\mathcal T_j u_L
    =
    \frac{s+p}{2}.
\end{equation}
Substituting into
Eq.~\eqref{eq:satellite_direct_projection},
we obtain
\begin{equation}
    \langle R_+^{(0)}|V|R_+^{(0)}\rangle
    =
    \langle L_+^{(0)}|V|L_+^{(0)}\rangle
\end{equation}
at arbitrary momentum and $h_0$.
Since the two reference states have the same
unperturbed energy $E_0$, the direct contribution
to the mass vanishes,
\begin{align}
    m_{\rm direct}
    \equiv \frac{1}{2}\big[
    &\langle R_+^{(0)}|V|R_+^{(0)}\rangle
    \notag\\
    -{}&
    \langle L_+^{(0)}|V|L_+^{(0)}\rangle
    \big]
    =0.
    \label{eq:satellite_direct_mass_zero}
\end{align}

At $\Gamma$, the diagonal contributions from
each imaginary hopping and its reverse cancel.
At finite momentum, the Bloch phases allow
nonzero diagonal contributions, but these remain
identical for the two circular orbital states.
The wavefunction-induced cancellation thus
extends to finite momentum, eliminating the
direct mass contribution linear in $h_0$,
including the symmetry-allowed
$h_0q^2\sigma_z$ term.
The off-diagonal matrix elements of $PVP$,
which generate the QBT reconstruction,
are not subject to this cancellation.

We next examine the mass coefficient. For uniform real hopping, the three cyclic
sublattice hopping blocks are identical at arbitrary momentum.
Defining
\begin{equation}
    F(\mathbf q)
    =
    -\sum_{j=1}^{3}
    \mathcal T_j
    e^{i\mathbf q\cdot\mathbf d^{(j)}},
\end{equation}
we have
\begin{equation}
    H_t(\mathbf q)
    =
    \begin{pmatrix}
        0 & F & F^\dagger\\
        F^\dagger & 0 & F\\
        F & F^\dagger & 0
    \end{pmatrix}.
\end{equation}
Its action on the reference states is
\begin{equation}
    H_t(\mathbf q)|\Psi_u\rangle
    =
    \frac{1}{\sqrt{3}}
    \begin{pmatrix}
        (F+F^\dagger)u\\
        (F+F^\dagger)u\\
        (F+F^\dagger)u
    \end{pmatrix}.
\end{equation}
The resulting state retains identical orbital
spinors on the three sublattices and therefore
remains within the $P$ subspace.
Consequently, at arbitrary momentum,
\begin{equation}
    PH_t(\mathbf q)Q
    =
    QH_t(\mathbf q)P
    =0.
    \label{eq:satellite_real_hopping_projection}
\end{equation}
This follows from the primitive translation
symmetry of the uniform real-hopping model.
Only the nonuniform imaginary hopping connects
the $P$ and $Q$ subspaces.

The BW Hamiltonian in Eq.~\eqref{eq:BW_Heff_E}
therefore reduces to
\begin{equation}
    H_{\rm eff}(E)
    =
    PHP
    +
    PH_{h_0}Q(E-QHQ)^{-1}QH_{h_0}P.
    \label{eq:satellite_BW_exact}
\end{equation}
Expanding jointly in $\mathbf q$ and $h_0$
gives the mass coefficient
\begin{equation}
    m(\mathbf q,h_0)
    =
    -\frac{(v^-)^2}{18\sqrt{3}v^+}h_0^3
    +\mathcal O(h_0^2q^3,h_0^3q^2,h_0^5).
    \label{eq:satellite_mass_joint_expansion}
\end{equation}

The cubic coefficient is independent of momentum and identical to that
obtained at $\Gamma$ in
Eq.~\eqref{eq:gamma_mass_corrected_appendix}.

\section{Symmetry-constrained \(k\cdot p\) theory and
Brillouin--Wigner perturbation}
\label{appendix:Brillouin Wigner perturbation}

We derive the two-band Hamiltonian from $C_3^\bigtriangleup$ and time-reversal constraints, then determine its coefficients using Brillouin--Wigner perturbation theory.

\subsection{Symmetry constraints on the \(k\cdot p\) Hamiltonian}

We project onto the fixed reference doublet
\begin{equation}
\bigl(|R_+^{(0)}\rangle,|L_+^{(0)}\rangle\bigr),
\end{equation}
which forms the QBT at \(\Gamma\) for \(h_0=0\). In this ordered basis we
define
\begin{equation}
\sigma_\pm=\frac{1}{2}(\sigma_x\pm i\sigma_y).
\end{equation}
The two states transform under \(C_3^\triangle\) as
\begin{equation}
U_{C_3}
=
\operatorname{diag}(\omega,\omega^{-1}),
\quad
\omega=e^{i2\pi/3},
\end{equation}
while time reversal is represented by
\begin{equation}
\Theta=\sigma_x K .
\end{equation}
The resulting transformation properties of the Pauli matrices are summarized
in Table~\ref{table:kp expansion}.

\begin{table}[h!]
\centering
\renewcommand{\arraystretch}{1.0}
\begin{tabular}{|c|c|c|}
\hline
& \makecell{\textbf{TR}\\
\((h_0,\mathbf q)\to(-h_0,-\mathbf q)\)}
& \makecell{\(\mathbf{C}_3^{\bigtriangleup}\)\\
\((U\sigma U^\dagger)\)}\\
\hline
\(\sigma_+\)
& \(\sigma_-\)
& \(e^{i4\pi/3}\sigma_+\) \\
\hline
\(\sigma_-\)
& \(\sigma_+\)
& \(e^{-i4\pi/3}\sigma_-\) \\
\hline
\(\sigma_z\)
& \(-\sigma_z\)
& \(\sigma_z\) \\
\hline
\end{tabular}
\caption{Transformation properties of Pauli matrices in the ordered
reference chiral basis
\((|R_+^{(0)}\rangle,|L_+^{(0)}\rangle)\). Together with the transformation
of \(q_\pm\), these determine the allowed terms in the two-band
\(k\cdot p\) Hamiltonian.}
\label{table:kp expansion}
\end{table}

Let
\begin{equation}
q_\pm=q_x\pm iq_y=q e^{\pm i\theta}.
\end{equation}
Under \(C_3^\triangle\),
\begin{equation}
q_\pm\rightarrow e^{\pm i2\pi/3}q_\pm .
\end{equation}
The projected Hamiltonian therefore takes the general form
\begin{equation}
H_{\rm eff}(\mathbf q)
=
\epsilon_0 I
+
m(h_0)\sigma_z
+
A(\mathbf q,h_0)\sigma_+
+
A^*(\mathbf q,h_0)\sigma_- .
\label{eq:app_kp_general}
\end{equation}

Expanding \(A\) in monomials \(q_+^a q_-^b\), covariance under
\(C_3^\triangle\) requires
\begin{equation}
a-b\equiv2\pmod 3 .
\end{equation}
The leading allowed momentum structures are therefore
\begin{equation}
q_-,
\quad
q_+^2.
\end{equation}
Time-reversal covariance,
\begin{equation}
\Theta H(h_0,\mathbf q)\Theta^{-1}
=
H(-h_0,-\mathbf q),
\end{equation}
further gives
\begin{equation}
A(-\mathbf q,-h_0)=A(\mathbf q,h_0).
\end{equation}
Since \(q_-\) is odd under \(\mathbf q\rightarrow-\mathbf q\), its
coefficient must be odd in \(h_0\), whereas the coefficient of \(q_+^2\)
is even. The leading off-diagonal structure is therefore
\begin{equation}
A(\mathbf q,h_0)
=
v h_0 q_-
+
u q_+^2
+
O(h_0^3q,h_0^2q^2,q^3),
\label{eq:app_allowed_A}
\end{equation}
where \(u\) and \(v\) are generally complex and depend on the microscopic
parameters and basis convention.

Equation~\eqref{eq:app_allowed_A} establishes the symmetry origin of the two
terms used in the main text. The \(q_+^2\) term produces the QBT at
\(h_0=0\), while the TR-breaking perturbation allows a linear term of
opposite angular winding, \(h_0q_-\). The symmetry analysis determines the
allowed structure but does not require \(v\neq0\); additional symmetries can
impose further constraints. For the nonuniform \(h_0\) perturbation studied
in the main text, the BW calculation below gives a finite \(v\).

\subsection{Brillouin--Wigner perturbation theory derivation}

We now determine the coefficients of the effective Hamiltonian by integrating
out the remaining four \(\Gamma\)-point states. Let \(P\) project onto
\((|R_+^{(0)}\rangle,|L_+^{(0)}\rangle)\) and \(Q=1-P\). Projecting the full
eigenvalue equation
\begin{equation}
H|\Psi\rangle=E|\Psi\rangle
\end{equation}
onto the two subspaces and eliminating \(Q|\Psi\rangle\) gives the exact BW
Hamiltonian
\begin{equation}
H_{\rm eff}(E)
=
PHP
+
PHQ(E-QHQ)^{-1}QHP .
\label{eq:BW_Heff_E}
\end{equation}

For a local expansion around \(\Gamma\), we keep the reference projector
\(P\) fixed and replace \(E\) in the resolvent by the unperturbed doublet
energy \(E_0\). This gives
\begin{equation}
H_{\rm eff}^{(\rm lin)}
=
PHP
+
PHQ(E_0-QHQ)^{-1}QHP .
\label{eq:BW_Heff_lin}
\end{equation}
Writing
\begin{equation}
H=H_0+V,
\end{equation}
where \(V\) contains both \(h_0\) and
\(\mathbf q=\mathbf k-\Gamma\), we define
\begin{equation}
G_0=(E_0-QH_0Q)^{-1}.
\end{equation}
Because \(P\) is constructed from eigenstates of \(H_0\),
\(PH_0Q=0\), and the BW expansion becomes
\begin{align}
H_{\rm eff}^{(\rm lin)}
=
PHP
&+
PVQG_0QVP \notag\\
&+
PVQG_0QVQG_0QVP
+\cdots .
\label{eq:BW_series}
\end{align}

We retain the leading terms of order
\(O(q^2)\), \(O(h_0q)\), and \(O(h_0^3)\).
The direct first-order projection of the TR-breaking perturbation vanishes,
\begin{equation}
PH_{h_0}P=0,
\end{equation}
as shown in Sec.~\ref{sec:band_symmetry}. Together with the oddness of the
mass under time-reversal covariance, this removes the linear and even-order
mass terms, leaving the cubic contribution as the leading splitting.

For
\begin{equation}
t_0=t_1=1,\quad
h_1=0,\quad
s=-1,
p=0,
\end{equation}
direct evaluation gives
\begin{equation}
H_{\rm eff}(\mathbf q)
=
E_0 I
+
m\sigma_z
+
A(\mathbf q)\sigma_+
+
A^*(\mathbf q)\sigma_-,
\label{eq:BW_main_result}
\end{equation}
with
\begin{align}
m
&=
\frac{h_0^3}{18\sqrt{3}},
\label{eq:BW_mass_coeff}\\
A(\mathbf q)
&=
\frac{h_0q}{\sqrt{3}}
e^{i(-\theta+\pi/6)}
+
\frac{q^2}{2}
e^{i(2\theta+2\pi/3)} .
\label{eq:BW_A_coeff}
\end{align}
Thus the explicit BW calculation reproduces the symmetry-allowed
\(h_0q_-\) and \(q_+^2\) structures and fixes their microscopic
coefficients.

Neglecting the parametrically smaller cubic mass, the zeros of
Eq.~\eqref{eq:BW_A_coeff} occur at \(\Gamma\) and at
\begin{equation}
q=\frac{2h_0}{\sqrt{3}},
\quad
\theta=-\frac{\pi}{2},\
\frac{\pi}{6},\
\frac{5\pi}{6}.
\label{eq:BW_dirac_locations}
\end{equation}
These are the three symmetry-related off-center Dirac points quoted in the
main text. Their displacement scales linearly with \(h_0\), while the mass
scale is cubic in \(h_0\).

Figure~\ref{fig:BW_overview} compares the resulting BW Hamiltonian with the
full six-band model. The BW expansion reproduces the low-energy dispersion
and the threefold gap structure near \(\Gamma\), while deviations increase
away from \(\Gamma\), where the frozen-manifold expansion is no longer
controlled.

\section{Uniform imaginary hopping in the t0--t1 model}
\label{app:uniform_h_t0t1}

We now ask a closely related question: whether adding a uniform imaginary hopping, \[ h_0=h_1\equiv h , \] to the \(t_0\neq t_1\) model can reproduce the cubic \(\Gamma\)-point mass mechanism discussed in the main text. This provides a useful control limit, because the real-bond inequivalence is retained while the time-reversal-breaking hopping no longer distinguishes inner and outer bonds. We use the same notation as in the rest of this appendix, \[ v^+ = s+p,\quad v^- = s-p . \]
At the \(\Gamma\) point, the Hamiltonian remains block diagonal in the
\(C^\triangle_3\)-angular-momentum basis,
\begin{equation}
    H(\Gamma)=H_O\oplus H_R\oplus H_L ,
    \label{eq:uniform_h_block_decomp}
\end{equation}
with the ordered basis
\begin{equation}
    \{
    |p_r,O\rangle, |p_t,O\rangle;\,
    |p_r,R\rangle, |p_t,R\rangle;\,
    |p_r,L\rangle, |p_t,L\rangle
    \}.
    \label{eq:uniform_h_basis}
\end{equation}
In this basis, the three \(2\times2\) blocks are
\begin{align}
H_O
&=
\frac{v^+}{2}(t_0+2t_1)\sigma_0
+
\frac{3\sqrt{3}}{2}v^+h\,\sigma_y
+
v^-(t_0-t_1)\sigma_z ,
\label{eq:uniform_h_HO}
\\[4pt]
H_R
&=
-\frac{v^+}{4}
    (t_0+2t_1+3\sqrt{3}h)\sigma_0
\nonumber\\
&\quad
+
\frac{3v^+}{4}
    (t_0+2t_1-\sqrt{3}h)\sigma_y
-
\frac{v^-}{2}(t_0-t_1)\sigma_z ,
\label{eq:uniform_h_HR}
\\[4pt]
H_L
&=
-\frac{v^+}{4}
    (t_0+2t_1-3\sqrt{3}h)\sigma_0
\nonumber\\
&\quad
-
\frac{3v^+}{4}
    (t_0+2t_1+\sqrt{3}h)\sigma_y
-
\frac{v^-}{2}(t_0-t_1)\sigma_z .
\label{eq:uniform_h_HL}
\end{align}
The real-hopping inequivalence \(t_0-t_1\) appears as a \(\sigma_z\)
orbital mass inside each \(O/R/L\) block. By contrast, the uniform imaginary
hopping enters only through the combination \(v^+h\). Thus, when \(v^+=0\),
the \(\Gamma\)-point Hamiltonian is exactly independent of \(h\).

As a consistency check, we extract the radial and
tangential diagonal hopping coefficients $a$ and $c$
from Eqs.~\eqref{eq:uniform_h_HO}--\eqref{eq:uniform_h_HL}
by inverting the $C_3^\triangle$ decomposition:
\begin{equation}
\begin{aligned}
a(h)&=\frac{3s-p}{4}t_0+pt_1
-\frac{3i}{4}(s+p)h,\\
c(h)&=\frac{3p-s}{4}t_0+st_1
-\frac{3i}{4}(s+p)h.
\end{aligned}
\label{eq:uniform_h_ac}
\end{equation}
In the orbital-isotropic limit $s=p$, each Slater--Koster
hopping matrix is proportional to the identity in the
Cartesian orbital basis, requiring equal radial and
tangential diagonal coefficients in the local basis.
Indeed,
\begin{equation}
a(h)=c(h)=s\left(\frac{t_0}{2}+t_1-\frac{3i}{2}h\right).
\label{eq:uniform_h_isotropic}
\end{equation}
This holds for both $h=0$ and finite uniform $h$.
\footnote{
The $h=0$ limit of Eqs.~\ref{eq:uniform_h_HR},~\ref{eq:uniform_h_HL} reads $a=\frac{1}{4}(3\sigma_{\rm in}-\pi_{\rm in})
+\pi_{\rm out}$, $c=\frac{1}{4}(3\pi_{\rm in}-\sigma_{\rm in})
+\sigma_{\rm out}$
in the notation of Ref.~\cite{seo_colossal_2021}, consistent with the $a=c$ identity  Eq.~\ref{eq:uniform_h_isotropic} of the orbital-isotropic limit $\sigma_{\rm in}=\pi_{\rm in}=t_0s$,
$\sigma_{\rm out}=\pi_{\rm out}=t_1s$; cf.~\cite{seo_colossal_2021} Eqs.~S7, S9.}

The exact eigenvalues are
\begin{align}
E_{O,\pm}
&=
\frac{v^+}{2}(t_0+2t_1)
\nonumber\\
&\quad
\pm
\left[
(v^-)^2(t_0-t_1)^2
+
\frac{27}{4}(v^+)^2h^2
\right]^{1/2},
\label{eq:uniform_h_EO}
\\[4pt]
E_{R,\pm}
&=
-\frac{v^+}{4}
    (t_0+2t_1+3\sqrt{3}h)
\nonumber\\
&\quad
\pm
\left[
\frac{(v^-)^2}{4}(t_0-t_1)^2
+
\frac{9(v^+)^2}{16}
    (t_0+2t_1-\sqrt{3}h)^2
\right]^{1/2},
\label{eq:uniform_h_ER}
\\[4pt]
E_{L,\pm}
&=
-\frac{v^+}{4}
    (t_0+2t_1-3\sqrt{3}h)
\nonumber\\
&\quad
\pm
\left[
\frac{(v^-)^2}{4}(t_0-t_1)^2
+
\frac{9(v^+)^2}{16}
    (t_0+2t_1+\sqrt{3}h)^2
\right]^{1/2}.
\label{eq:uniform_h_EL}
\end{align}

We now define three useful \(\Gamma\)-point energy separations. The
\(O\)-sector splitting is
\begin{align}
\Delta_O
&\equiv E_{O,+}-E_{O,-}
\nonumber\\
&=
\left[
4(v^-)^2(t_0-t_1)^2
+
27(v^+)^2h^2
\right]^{1/2}.
\label{eq:uniform_h_gap_O}
\end{align}
The splittings between the corresponding chiral levels are
\begin{equation}
    \Delta_+ \equiv E_{R,+}-E_{L,+},
    \quad
    \Delta_- \equiv E_{R,-}-E_{L,-}.
    \label{eq:uniform_h_chiral_gap_def}
\end{equation}
Using Eqs.~\eqref{eq:uniform_h_ER} and \eqref{eq:uniform_h_EL}, they are
\begin{align}
\Delta_+
&=
-\frac{3\sqrt{3}}{2}v^+h
\nonumber\\
&\quad
+
\left[
\frac{(v^-)^2}{4}(t_0-t_1)^2
+
\frac{9(v^+)^2}{16}
    (t_0+2t_1-\sqrt{3}h)^2
\right]^{1/2}
\nonumber\\
&\quad
-
\left[
\frac{(v^-)^2}{4}(t_0-t_1)^2
+
\frac{9(v^+)^2}{16}
    (t_0+2t_1+\sqrt{3}h)^2
\right]^{1/2},
\label{eq:uniform_h_gap_plus}
\\[6pt]
\Delta_-
&=
-\frac{3\sqrt{3}}{2}v^+h
\nonumber\\
&\quad
-
\left[
\frac{(v^-)^2}{4}(t_0-t_1)^2
+
\frac{9(v^+)^2}{16}
    (t_0+2t_1-\sqrt{3}h)^2
\right]^{1/2}
\nonumber\\
&\quad
+
\left[
\frac{(v^-)^2}{4}(t_0-t_1)^2
+
\frac{9(v^+)^2}{16}
    (t_0+2t_1+\sqrt{3}h)^2
\right]^{1/2}.
\label{eq:uniform_h_gap_minus}
\end{align}

The small-\(h\) expansion shows that the uniform-\(h\) model has a
different hierarchy from the nonuniform \(h_0\) model discussed in the main
text.  For the upper chiral doublet, the linear-in-\(h\) coefficient is
itself suppressed by the real-bond anisotropy: near \(t_0=t_1\),
\(E_{R,+}-E_{L,+}\sim [(t_0-t_1)^2/(t_0+2t_1)^2]h\), and it vanishes exactly
at \(t_0=t_1\) as expected from rotational symmetry.  Therefore these linear chiral splittings should be distinguished from the main-text
nonuniform-\(h_0\) model, where the upper chiral doublet splitting is cubic
in $h_0$. By contrast, the lower chiral splitting remains linear,
\(E_{R,-}-E_{L,-}\sim h\).  The two remaining separations in the lower
four-state manifold, \(E_{O,+}-E_{R,-}\) and \(E_{L,-}-E_{O,-}\), are
controlled primarily by the real-bond anisotropy and therefore scale as
\(|t_0-t_1|\) close to the equivalent-hopping limit.  Thus a uniform
imaginary hopping does not generate the cubic upper-doublet mass; instead,
the dominant low-energy hierarchy is set by the coexistence of the real-bond
anisotropy \(t_0-t_1\) and the lower-sector linear splitting in \(h\).

Each \(2\times2\) block can be written as
\begin{equation}
    H_\alpha
    =
    d_{\alpha,0}\sigma_0
    +
    d_{\alpha,y}\sigma_y
    +
    d_{\alpha,z}\sigma_z ,
    \quad
    \alpha=O,R,L .
    \label{eq:uniform_h_generic_block}
\end{equation}
The identity component \(d_{\alpha,0}\) shifts both levels in a given block
and does not affect the eigenvectors.  The orbital composition is therefore
controlled only by the two-component vector
\((d_{\alpha,y},d_{\alpha,z})\).  For the three blocks,
\begin{align}
d_{O,y}
&=
\frac{3\sqrt{3}}{2}v^+h,
&
d_{O,z}
&=
v^-(t_0-t_1),
\label{eq:uniform_h_O_dydz}
\\[4pt]
d_{R,y}
&=
\frac{3v^+}{4}
(t_0+2t_1-\sqrt{3}h),
&
d_{R,z}
&=
-\frac{v^-}{2}(t_0-t_1),
\label{eq:uniform_h_R_dydz}
\\[4pt]
d_{L,y}
&=
-\frac{3v^+}{4}
(t_0+2t_1+\sqrt{3}h),
&
d_{L,z}
&=
-\frac{v^-}{2}(t_0-t_1).
\label{eq:uniform_h_L_dydz}
\end{align}
Defining
\begin{equation}
    r_\alpha
    =
    \sqrt{d_{\alpha,y}^2+d_{\alpha,z}^2},
    \label{eq:uniform_h_ralpha}
\end{equation}
the eigenvalues of the nontrivial part of the block are
\(\pm r_\alpha\).  A convenient gauge choice for the corresponding
eigenstates is
\begin{align}
|\psi_{\alpha,+}\rangle
&=
\frac{1}{\mathcal N_{\alpha,+}}
\left[
|p_r,\alpha\rangle
+
i
\frac{r_\alpha-d_{\alpha,z}}
     {d_{\alpha,y}}
|p_t,\alpha\rangle
\right],
\label{eq:uniform_h_eigenstate_plus}
\\[4pt]
|\psi_{\alpha,-}\rangle
&=
\frac{1}{\mathcal N_{\alpha,-}}
\left[
|p_r,\alpha\rangle
-
i
\frac{r_\alpha+d_{\alpha,z}}
     {d_{\alpha,y}}
|p_t,\alpha\rangle
\right].
\label{eq:uniform_h_eigenstate_minus}
\end{align}
Equivalently, one may introduce an orbital mixing angle
\(\theta_\alpha\) through
\begin{equation}
    \cos\theta_\alpha
    =
    \frac{d_{\alpha,z}}{r_\alpha},
    \quad
    \sin\theta_\alpha
    =
    \frac{d_{\alpha,y}}{r_\alpha}.
    \label{eq:uniform_h_theta_def}
\end{equation}
Then the same eigenstates can be written as
\begin{align}
|\psi_{\alpha,+}\rangle
&=
\cos\frac{\theta_\alpha}{2}
|p_r,\alpha\rangle
+
i\sin\frac{\theta_\alpha}{2}
|p_t,\alpha\rangle ,
\label{eq:uniform_h_angle_eigenstate_plus}
\\[4pt]
|\psi_{\alpha,-}\rangle
&=
\sin\frac{\theta_\alpha}{2}
|p_r,\alpha\rangle
-
i\cos\frac{\theta_\alpha}{2}
|p_t,\alpha\rangle .
\label{eq:uniform_h_angle_eigenstate_minus}
\end{align}

\section{Symmetry operations and quantum numbers at the
$\Gamma$ point}
\label{appendix:symmetry}

We summarize the $C_3$ quantum numbers of the
$O$, $R$, and $L$ states at $\Gamma$.
The up-triangle rotation labels these sectors for
the hopping parameters considered here, while
the down-triangle rotation and orbital chirality
provide additional quantum numbers in the
equivalent-hopping limit.
\begin{table}[t]
\centering
\setlength{\tabcolsep}{8pt}
\begin{tabular}{c|c|c|c}
\hline\hline
State
& $\ell$
& $\chi_{\rm orb}$
& $m_{C_3}^{\bigtriangledown}$ \\
\hline
$O_+$ & $0$  & $-1$ & $-2$ \\
$O_-$ & $0$  & $+1$ & $2$  \\
$R_+$ & $-1$ & $-1$ & $-3$ \\
$R_-$ & $-1$ & $+1$ & $1$  \\
$L_+$ & $+1$ & $+1$ & $3$  \\
$L_-$ & $+1$ & $-1$ & $-1$ \\
\hline\hline
\end{tabular}
\caption{
Symmetry quantum numbers of the six $\Gamma$-point
eigenstates in the $O/R/L$ decomposition.
The sublattice angular momentum
$\ell\in\{0,\pm1\}$ is associated with the
up-triangle rotation $C_3^{\bigtriangleup}$ and
labels the $O$, $R$, and $L$ blocks of $H(\Gamma)$.
The orbital chirality $\chi_{\rm orb}$ is the
eigenvalue of $\sigma_y$ in the local $(p_r,p_t)$
orbital basis.
The down-triangle rotation label
$m_{C_3}^{\bigtriangledown}$ follows from
Eq.~\eqref{eq:C3_down_quantum_number} and is
defined modulo $3$.
The latter two labels are good quantum numbers
only in the equivalent-hopping limit
$t_0=t_1$ and $h_0=h_1$.
}
\label{table:angular_momentum_symmetry}
\end{table}

\subsubsection{$C_3^{\bigtriangleup}$:
co-rotating basis and $O/R/L$ block decomposition}
\label{sec:symmetry_A1}

The operation $C_3^{\bigtriangleup}$ is a real-space
counterclockwise rotation by $2\pi/3$ about the center
of an up triangle.
It acts simultaneously on the sublattice positions and
on the local Te $p$-orbital doublet.
In this work we use the co-rotating local orbital basis
\[
(A,B,C)\otimes(p_r,p_t),
\]
where the local orbitals $(p_r,p_t)_\alpha$ on sublattice
$\alpha\in\{A,B,C\}$ are defined in
Eq.~\eqref{eq:local_rotation}.

With this convention, the orbital rotation induced by
$C_3^{\bigtriangleup}$ is absorbed into the definition
of the local axes.
Therefore, at the $\Gamma$ point,
$C_3^{\bigtriangleup}$ acts only by cyclically
permuting the sublattices:
\begin{equation}
\hat C_3^{\bigtriangleup}
\;\xrightarrow{(A,B,C)\otimes(p_r,p_t)}\;
P\otimes I_{\rm orb},
\label{eq:C3_phys_corot}
\end{equation}
where $P$ acts as $A\to B\to C\to A$, and
$I_{\rm orb}$ is the $2\times2$ identity in the
local orbital doublet.

At the $\Gamma$ point, the Hamiltonian commutes with
$\hat C_3^{\bigtriangleup}$. We diagonalize the cyclic permutation $P$.
Let
\begin{equation}
\omega=e^{i2\pi/3}.
\end{equation}
For each local orbital $p_\mu\in\{p_r,p_t\}$,
we define
\begin{equation}
|p_\mu,\ell\rangle
=
\frac{1}{\sqrt{3}}
\sum_{n=0}^{2}
\omega^{\ell n}
|\alpha_n:p_\mu\rangle,
\quad
\alpha_0=A,\quad
\alpha_1=B,\quad
\alpha_2=C,
\end{equation}
with $\ell=0,+1,-1$.

Since $C_3^{\bigtriangleup}$ cyclically sends
$A\to B\to C\to A$, these states transform as
\begin{equation}
\hat C_3^{\bigtriangleup}|p_\mu,\ell\rangle
=
\omega^{-\ell}|p_\mu,\ell\rangle.
\end{equation}

We identify
\begin{equation}
O:\ell=0,\quad
R:\ell=-1,\quad
L:\ell=+1.
\label{eq:symmetry_ORL_labels}
\end{equation}
Thus $R$ corresponds to the sublattice phase pattern
$(1,\omega^2,\omega)$, while $L$ corresponds to
$(1,\omega,\omega^2)$.

In the ordered basis
\begin{equation}
\left\{
|p_r,O\rangle,|p_t,O\rangle;
|p_r,R\rangle,|p_t,R\rangle;
|p_r,L\rangle,|p_t,L\rangle
\right\},
\end{equation}
the $\Gamma$-point Hamiltonian becomes block diagonal,
\begin{equation}
H(\Gamma)
=
\mathrm{diag}(H_O,H_R,H_L).
\label{eq:symmetry_gamma_block_decomposition}
\end{equation}
The explicit forms of the $2\times2$ blocks and their
eigenvalues are given in
Appendix~\ref{appendix:block-diagnolizing H gamma}.

\subsubsection{$C_3^{\bigtriangledown}$,
orbital chirality, and the equivalent-hopping limit}

The triangular lattice also admits a threefold rotation
$C_3^{\bigtriangledown}$ about the center of a down
triangle.
Unlike $C_3^{\bigtriangleup}$, this operation is not
a symmetry for generic hopping parameters, because
the model distinguishes inner and outer bonds.

At the $\Gamma$ point, in the local $(p_r,p_t)$ basis,
the down-triangle rotation is represented as
\begin{equation}
\hat C_3^{\bigtriangledown}
\;\xrightarrow{(A,B,C)\otimes(p_r,p_t)}\;
P^{-1}\otimes
e^{i\frac{4\pi}{3}\sigma_y},
\label{eq:C3_down_symmetry_appendix}
\end{equation}
where $P^{-1}$ acts as $A\to C\to B\to A$.

The operation $C_3^{\bigtriangledown}$ becomes a
symmetry only in the equivalent-hopping limit,
\begin{equation}
t_0=t_1,
\quad
h_0=h_1.
\label{eq:equivalent_hopping_condition}
\end{equation}
In this limit, the distinction between inner and
outer bonds disappears.
At $\Gamma$, all Bloch phase factors are unity,
and the three Slater--Koster hopping matrices related
by $C_3$ enter with identical weights.
Their sum is proportional to the identity in orbital
space.
As a result, the $\Gamma$-point Hamiltonian becomes
invariant under uniform rotations of the local orbital
doublet.

This emergent orbital rotation is generated by
\begin{equation}
J_z^{\rm orb}
=
I_3\otimes\sigma_y,
\label{eq:orbital_chirality_generator}
\end{equation}
which acts only in the orbital subspace.
Therefore, in the equivalent-hopping limit, the
orbital sector can be labeled by the eigenvalue
of $\sigma_y$:
\begin{equation}
\sigma_y|\chi_{\rm orb}\rangle
=
\chi_{\rm orb}|\chi_{\rm orb}\rangle,
\quad
\chi_{\rm orb}=\pm1.
\label{eq:orbital_chirality_eigenvalue}
\end{equation}
We denote this eigenvalue as the orbital chirality.

Away from the equivalent-hopping limit,
$\chi_{\rm orb}$ is no longer a good quantum number,
although the $O/R/L$ labels associated with
$C_3^{\bigtriangleup}$ remain useful.

Combining the sublattice angular momentum and orbital
chirality gives the down-triangle rotation quantum number.
Since
\begin{equation}
P^{-1}|p_\mu,\ell\rangle
=
\omega^\ell|p_\mu,\ell\rangle
\end{equation}
and
\begin{equation}
e^{i\frac{4\pi}{3}\sigma_y}
|\chi_{\rm orb}\rangle
=
\omega^{2\chi_{\rm orb}}
|\chi_{\rm orb}\rangle,
\end{equation}
we obtain
\begin{equation}
\hat C_3^{\bigtriangledown}
|\ell,\chi_{\rm orb}\rangle
=
\omega^{m_{C_3}^{\bigtriangledown}}
|\ell,\chi_{\rm orb}\rangle,
\end{equation}
where
\begin{equation}
m_{C_3}^{\bigtriangledown}
=
\ell+2\chi_{\rm orb}
\pmod 3.
\label{eq:C3_down_quantum_number}
\end{equation}

The label $m_{C_3}^{\bigtriangledown}$ is a good quantum number only in the equivalent-hopping limit of Eq.~\eqref{eq:equivalent_hopping_condition}.

\end{document}